\documentclass[a4paper,10pt]{article}
\usepackage{ifluatex}

\ifluatex 
    \usepackage{fontspec}
    \defaultfontfeatures{Ligatures={TeX}}
\else
    \usepackage[latin1]{inputenc}
    \usepackage[T2A,T1]{fontenc}
\fi

\usepackage{etoolbox}
\robustify{\underline}
\usepackage{setspace}
\usepackage{enumerate}
\usepackage[english]{babel}
\usepackage{enumerate}
\usepackage{amsmath,amssymb}
\usepackage{array,booktabs}
\usepackage{tcolorbox}
\usepackage{graphicx}
\usepackage{amsthm}
\usepackage{bbm}
\usepackage{empheq}
\usepackage{bm}
\usepackage{mathtools}
\usepackage[nottoc,numbib]{tocbibind}
\usepackage{tikz}
\usepackage[artemisia]{textgreek}
\usepackage{selinput}
\usepackage{
nameref,
hyperref,
cleveref,
}
\hypersetup{hidelinks}

\usetikzlibrary{positioning ,shadows,matrix,calc,decorations.pathmorphing,shapes,decorations.pathreplacing,calligraphy}
\usepackage{upgreek}
\usepackage{cmbright}
\usepackage{wasysym}
\usepackage{slashed}
\usepackage{concmath}
\usepackage{bigints}
\usepackage{setspace}
\usepackage{scalerel,stackengine}
\stackMath
\newcommand\reallywidehat[1]{%
\savestack{\tmpbox}{\stretchto{%
  \scaleto{%
    \scalerel*[\widthof{\ensuremath{#1}}]{\kern-.6pt\bigwedge\kern-.6pt}%
    {\rule[-\textheight/2]{1ex}{\textheight}}
  }{\textheight}%
}{0.5ex}}%
\stackon[1pt]{#1}{\tmpbox}%
}

\SelectInputMappings{  
  cacute={ć},          
  lslash={ł}           
}

\AtBeginDocument{\let\latexlabel\label}

\newcommand*{\doubleequation}[3][]{%
    \par\vskip\abovedisplayskip\noindent
    \if\relax\detokenize{#1}\relax
       \let\@dblLabelI\@empty
       \let\@dblLabelII\@empty
    \else 
       \@dblequationAux #1,%
    \fi
    \makebox[0.5\linewidth-1.5em]{%
     \hspace{\stretch2}%
     \makebox[0pt]{$\displaystyle #2$}%
     \hspace{\stretch1}%
    }%
    \makebox[0.5\linewidth-1.5em]{%
     \hspace{\stretch1}%
     \makebox[0pt]{$\displaystyle #3$}%
     \hspace{\stretch2}%
    }%
    \makebox[3em][r]{(%
  \refstepcounter{equation}\theequation\@dblLabelI, 
  \refstepcounter{equation}\theequation\@dblLabelII)}%
  \par\vskip\belowdisplayskip
}

\makeatletter
\newcommand{\AlignFootnote}[1]{%
  \ifmeasuring@
    \chardef\@tempfn=\value{footnote}%
    \footnotemark
    \setcounter{footnote}{\@tempfn}%
  \else
    \iffirstchoice@
      \footnote{#1}%
    \fi
  \fi}
\makeatother

\newtheorem{thm}{Theorem}
\newtheorem{theorem*}{Theorem}
\newtheorem{lemma}[thm]{Lemma}
\newtheorem{proposition}[thm]{Proposition}
\newtheorem{corollary}{Corollary}
\newtheorem{defin}{Definition}
\theoremstyle{definition}

\newtheorem{remark}{Remark}
\numberwithin{thm}{section}
\numberwithin{corollary}{section}
\numberwithin{remark}{section}
\numberwithin{defin}{section}
\newtheorem*{notation*}{Notation}
\numberwithin{equation}{section}

\makeatletter
\def\namedlabel#1#2{\begingroup
   \def\@currentlabel{#2}%
   \label{#1}\endgroup
}
\makeatother

\renewcommand{\Re}{\operatorname{Re}}

\usepackage{lmodern}
\usepackage[margin=3cm]{geometry}
\usepackage{verbatim}
\usepackage{fullpage}
\usepackage{amsthm}
\usepackage[affil-it]{authblk}
\usepackage{mathrsfs}
\usepackage{graphicx}

\newcommand{\divo}{\mathring{\slashed{\mathrm{div}}}\,}
\newcommand{\divr}{\slashed{\mathrm{div}}}

\newcommand{\sln}{\slashed{\nabla}}
\newcommand{\slno}{\mathring{\sln}}
\newcommand{\lap}{\slashed{\Delta}}
\newcommand{\lapo}{\mathring{\lap}}
\newcommand{\fancyt}{-2\fancydstarring_2\fancydstarring_1}

\newcommand{\curlr}{\slashed{\text{curl}}}

\newcommand{\nablau}{\Omega\slashed{\nabla}_3}
\newcommand{\nablav}{\Omega\slashed{\nabla}_4}

\newcommand{\fancyd}{\slashed{\mathcal{D}}}
\newcommand{\fancydring}{\mathring{\slashed{\mathcal{D}}}}
\newcommand{\fancydstar}{\slashed{\mathcal{D}}^\star}
\newcommand{\fancydstarring}{\mathring{\slashed{\mathcal{D}}}^\star}

\newcommand{\overone}{\stackrel{\mbox{\scalebox{0.4}{(1)}}}}
\newcommand{\slashednabla}{\slashed{\nabla}}

\newcommand{\TSp}{\mathop{\mathbb{TS}^+}}

\newcommand{\trx}{\overone{\Omega tr\chi}}
\newcommand{\trxbar}{\overone{\Omega tr\underline\chi}}

\newcommand{\fourthorder}{\mathring{\fancydstar_2}\mathring{\fancydstar_1}\mathring{\overline{\fancyd}}_1\mathring{\fancyd_2}}
\def\R{\ensuremath\mathbb{R}}

\DeclareMathOperator{\tr}{tr}

\DeclareFontFamily{U} {cmmi}{}

\DeclareFontShape{U}{cmmi}{m}{n}{
  <-6> cmmi5
  <6-7> cmmi6
  <7-8> cmmi7
  <8-9> cmmi8
  <9-10> cmmi9
  <10-12> cmmi10
  <12-> cmmi12}{}

\DeclareSymbolFont{Xcmmi} {U} {cmmi}{m}{n}

\DeclareMathSymbol{\Sigma}{\mathord}{Xcmmi}{24}

\newcommand{\hor}{U_{\mathrm{hor}}}
\newcommand{\out}{U_{\mathrm{inf}}}
\newcommand{\horb}{\overline{U}_{\mathrm{hor}}}
\newcommand{\outb}{\overline{U}_{\mathrm{inf}}}

\usepackage{multirow}
\usepackage{titling}
\usepackage{breqn}
\usepackage{tensor}
\graphicspath{ {/home/hm532} }
\usepackage[backend=biber,maxbibnames=99]{biblatex}
\usepackage{accents}
\newcommand\bref[1]{(\ref{#1})}
\makeatletter
\patchcmd{\@maketitle}{\LARGE \@title}{\fontsize{16}{19.2}\selectfont\@title}{}{}
\makeatother

\newtheoremstyle{named}{}{}{\itshape}{}{\bfseries}{.}{.5em}{\thmnote{#3}}
\theoremstyle{named}
\newtheorem*{namedtheorem}{Theorem}

\newcommand{\dw}{\sin\theta d\theta d\phi}

\DeclareSymbolFont{lettersA}{U}{txmia}{m}{it}
\DeclareMathSymbol{\rhoup}{\mathord}{lettersA}{26}
\DeclareMathSymbol{\phiup}{\mathord}{lettersA}{30}
\DeclareMathSymbol{\alphaup}{\mathord}{lettersA}{11}
\DeclareMathSymbol{\psiup}{\mathord}{lettersA}{32}
\DeclareMathSymbol{\varrhoup}{\mathord}{lettersA}{37}
\DeclareMathSymbol{\etaup}{\mathord}{lettersA}{17}

\newcommand{\Olin}{\Omega^{-1}\accentset{\scalebox{.6}{\mbox{\tiny (1)}}}{\Omega}}
\newcommand{\Olino}{\accentset{\scalebox{.6}{\mbox{\tiny (1)}}}{\Omega}}
\newcommand{\glinh}{\accentset{\scalebox{.6}{\mbox{\tiny (1)}}}{\hat{\slashed{g}}}}
\newcommand{\glin}{\accentset{\scalebox{.6}{\mbox{\tiny (1)}}}{\slashed{g}}}
  \newcommand{\glinto}{\accentset{\scalebox{.6}{\mbox{\tiny (1)}}}{\sqrt{\slashed{g}}}}
\newcommand{\bmlin}{\accentset{\scalebox{.6}{\mbox{\tiny (1)}}}{b}}

\newcommand{\hp}{\mathscr{H}^+}
\renewcommand{\hm}{\mathscr{H}^-}

\newcommand{\scrip}{\mathscr{I}^+}
\newcommand{\scrim}{\mathscr{I}^-}

\newcommand{\xblin}{\accentset{\scalebox{.6}{\mbox{\tiny (1)}}}{\underline{\hat{\chi}}}}
\newcommand{\xlin}{\accentset{\scalebox{.6}{\mbox{\tiny (1)}}}{{\hat{\chi}}}}

\newcommand{\eblin}{\accentset{\scalebox{.6}{\mbox{\tiny (1)}}}{\underline{\eta}}}
\newcommand{\elin}{\accentset{\scalebox{.6}{\mbox{\tiny (1)}}}{{\eta}}}
\newcommand{\otx}{\accentset{\scalebox{.6}{\mbox{\tiny (1)}}}{\left(\Omega\tr\chi\right)}}
\newcommand{\otxb}{\accentset{\scalebox{.6}{\mbox{\tiny (1)}}}{\left(\Omega\tr\underline{\chi}\right)}}
\newcommand{\olin}{\accentset{\scalebox{.6}{\mbox{\tiny (1)}}}{\omega}}
\newcommand{\olinb}{\accentset{\scalebox{.6}{\mbox{\tiny (1)}}}{\underline{\omega}}}

\newcommand{\xlins}{\accentset{\scalebox{.6}{\mbox{\tiny (1)}}}{{\hat{{\upchi}}}}}

\newcommand{\ablins}{\accentset{\scalebox{.6}{\mbox{\tiny (1)}}}{\underline{\upalpha}}}
\newcommand{\alins}{\accentset{\scalebox{.6}{\mbox{\tiny (1)}}}{{\upalpha}}}

\newcommand{\ablin}{\accentset{\scalebox{.6}{\mbox{\tiny (1)}}}{\underline{\alpha}}}
\newcommand{\alin}{\accentset{\scalebox{.6}{\mbox{\tiny (1)}}}{{\alpha}}}
\newcommand{\pblin}{\accentset{\scalebox{.6}{\mbox{\tiny (1)}}}{\underline{\psi}}}
\newcommand{\plin}{\accentset{\scalebox{.6}{\mbox{\tiny (1)}}}{{\psi}}}

\newcommand{\bblin}{\accentset{\scalebox{.6}{\mbox{\tiny (1)}}}{\underline{\beta}}}
\newcommand{\blin}{\accentset{\scalebox{.6}{\mbox{\tiny (1)}}}{{\beta}}}
\newcommand{\rlin}{\accentset{\scalebox{.6}{\mbox{\tiny (1)}}}{\rho}}
\newcommand{\slin}{\accentset{\scalebox{.6}{\mbox{\tiny (1)}}}{{\sigma}}}
\newcommand{\Klin}{\accentset{\scalebox{.6}{\mbox{\tiny (1)}}}{K}}

\newcommand{\Psilin}{\accentset{\scalebox{.6}{\mbox{\tiny (1)}}}{\Psi}}
\newcommand{\Psilinb}{\accentset{\scalebox{.6}{\mbox{\tiny (1)}}}{\underline{\Psi}}}

\newcommand{\fullsystem}{\bref{metric transport in 4 direction trace}-\bref{Gauss}\,}

\newcommand{\al}{\alpha}
\newcommand{\alb}{\underline{\alpha}}

\newcommand{\Psib}{\underline{\Psi}}

\DeclareMathAlphabet{\mathpzc}{OT1}{pzc}{m}{it}

\author{Hamed Masaood}

\affil{ Princeton Gravity Initiative, Princeton University\\
Washington Road, Princeton, 08544 NJ, United States of America}

\title{On solutions to the linearised Einstein equations on the Schwarzschild exterior with no incoming radiation from the past event horizon}

\DeclareMathVersion{normal2}

\newcommand{\RWspace}{\mathcal{E}_{\hp}^{\mathrm{RW}}}
\newcommand{\plustwospace}{\mathcal{E}_{\hp}^{+2}}
\newcommand{\minustwospace}{\mathcal{E}_{\hp}^{-2}}

\begin{document}

\maketitle

\begin{abstract}
    We address the blueshift obstruction to backwards scattering constructions of horizon-regular gravitational perturbations to the Schwarzschild exterior. Under a condition of no incoming radiation from the past event horizon, we construct solutions to the linearised Einstein equations in double null gauge by prescribing the radiation field of the outgoing null shear on the future event horizon alone. We identify a class of admissible radiation fields for which we prove existence and uniqueness and establish the extendibility of the resulting solutions across the future event horizon as $H^1_{loc}$ tensor fields. This class admits polynomially decaying radiation fields with arbitrary spherical harmonic support on $\ell\geq2$. At the level of the Regge–Wheeler equation, the condition of no incoming radiation from the past event horizon allows us to circumvent the blueshift obstruction at the expense of a low-frequency condition on the prescribed horizon data. We derive quantitative lower bounds on the transmission coefficient across the full range of frequencies and angular momenta, and obtain an explicit sufficient condition, which defines our admissible class, ensuring that the induced radiation field at future null infinity has finite energy.
\end{abstract}

\tableofcontents

\section{Introduction}

In \cite{mas26}, we initiated a program to resolve the blueshift obstruction to scattering constructions of horizon-regular perturbations to the Schwarzschild spacetime. Indeed, the Equivalence Principle motivates us to require that perturbations have finite local energy as measured by freely falling observers. On the other hand, solutions to the backwards scattering problems on black hole spacetimes, even in the linear regime, tend to form singularities near the event horizon due to the blueshift effect in the case of polynomially decaying scattering data (see \cite{DRSR14}, \cite{DSR17}). The existing literature on black hole scattering theory (\cite{DimockKayI}, \cite{Nicolas}, \cite{DRSR14}, \cite{mas26}, \cite{M2050}) relies crucially in the linear regime on the existence of a time-translation isometry that supplies the energy conservation law which enables the control of a solution evolved backwards in time from scattering data on the future null infinity and event horizon. It is precisely because of the incompatibility of a coercive conserved energy with the redshift effect that the conserved energy associated with time-translation invariance degenerates at the event horizon and loses control of perturbations there. In the nonlinear regime, scattering constructions are restricted to scattering data that decays exponentially at a rate that is determined by the surface gravity of the background black hole \cite{DHR18}.

We focused in \cite{mas26} on the case of linear scalar perturbations to the Schwarzschild exterior of fixed spherical harmonic dependence. We take a further step in this paper by considering a class of linear gravitational perturbations without restriction to finitely many spherical harmonic modes. Specifically, we examine the case of solutions to the linearised Einstein equations in the Schwarzschild exterior in double null gauge \emph{whose gauge invariant curvature components carry no incoming radiation from the past event horizon}. We identify a space of radiation fields on the future event horizon for which we prove the existence and uniqueness of solutions to the linearised system attaining the given radiation field for the outgoing shear, $\xlin$, along the future event horizon. The scattering theory presented in this paper achieves two objectives:
\begin{enumerate}
    \item Our scattering construction admits a class of polynomially decaying radiation fields along the future event horizon, without restriction to fixed or finitely many spherical harmonic modes.
    
    \item The solutions we construct via our scattering theory are extendible across the future event horizon as $H^1_{loc}$ tensor fields.
\end{enumerate}

Let us recall that for the Regge--Wheeler equation, which reads in scalar form
\begin{align}\label{RW intro equation}
    \partial_u\partial_v f-\Omega^2\lap f-6M\frac{\Omega^2}{r^3}f=0,
\end{align}
where $\lap$ is the Laplacian on the round sphere, the blueshift problem in the scattering problem arises due to the fact that the conserved energy generated by time translation invariance fails to preserve control over the transverse null derivative,
\begin{align}\label{regularity assumption}
    \int_{u_0}^\infty\int_{S^2} du\,d\mathrm{Vol}_{S^2}\,\frac{1}{\Omega^2}|\partial_uf({u},v)|^2.
\end{align}
The difficulty of controlling the above derivative in backwards scattering can be made manifest via \eqref{RW intro equation}, which gives
\begin{align}\label{blueshift estimate}
    \partial_v\left(\frac{1}{\Omega^2}\partial_uf\right)+\frac{1}{2M}\left(\frac{1}{\Omega^2}\partial_uf\right)\sim\frac{1}{(2M)^2}(\lapo+3)f.
\end{align}
The favourable sign of the zeroth order term on the left hand side in \eqref{blueshift estimate} above in forwards evolution is a manifestation of the redshift effect. In backwards scattering, this sign becomes unfavourable, giving rise to the blueshift obstruction. By requiring that the radiation field vanish along the past event horizon and be supported on $v\geq0$ along the future event horizon, we obtain a solution which vanishes identically for $v\leq0$. We may therefore recover control of \eqref{regularity assumption} by applying the redshift estimate forwards in time from $v=0$. Note however that our condition at the past event horizon trades the blueshift obstruction for a low frequency condition on radiation fields at the event horizon. Namely, the radiation field at future null infinity must satisfy the condition 
\begin{align}\label{intro prescrip}
    \hat{f}_{\ell,m,\scrip}=-\frac{R(\omega/2,\ell)}{T(\omega/2,\ell)}\hat{f}_{\ell,m,\hp},
\end{align}
where $R$ is the outer reflection coefficient and $T$ is the transmission coefficient for the Regge--Wheeler equation (see already Proposition \ref{scattering matrix relations among fixed frequency radiation fields}). Key to our construction are quantitative lower bounds on the transmission coefficient of the Regge--Wheeler equation on Schwarzschild, valid across the entire frequency $\omega$ and angular momentum $\ell$ parameter space. Applying the general transmission bounds of Visser \cite{Visser} and the bounds on Schwarzschild given by Visser and Boonserm in \cite{Boonserm}, we obtain explicit control of the dependence of these lower bounds on $\omega$ and $\ell$. Specifically, we handle the low frequency behaviour of $T$ by applying the method of \cite{Visser} with the auxiliary function $h=\sqrt{\omega^2+V_{\ell}}$, where $V_{\ell}=\ell(\ell+1)\frac{\Omega^2}{r^2}-\frac{6M\Omega^2}{r^3}$. The resulting estimates enable us to sum over all spherical harmonic modes.

We emphasise that the scattering theory presented in this paper is parameterised entirely by radiation fields on the future event horizon. This is enabled by the fact that we demand the vanishing of the gauge-invariant components of our system along the past event horizon. Combining the prescribed radiation field along the future event horizon, as well as the no radiation condition along the past event horizon, already implies uniqueness in the case of the Regge--Wheeler and Teukolsky equations, as well as local existence in the case of the fixed spherical harmonic mode versions of these equations. The question of global existence in the finite energy class is then reduced, for the case of the Regge--Wheeler equation, to establishing that the induced radiation field via \eqref{intro prescrip} along future null infinity has finite energy. It is precisely here that our estimates on the transmission coefficient allow us to assert existence of solutions for the full equations. 

Our restriction to solutions with no incoming radiation from the past event horizon imposes a hierarchy of lower bounds on the rates of polynomial decay that radiation along the future event horizon can achieve. Specifically, for finite energy solutions of the Regge--Wheeler equation admitting an asymptotic expansion in inverse integer powers of $v$ of its radiation field along the future event horizon, the radiation field then satisfies
\begin{align}
    |\Psi_{\ell,m}|\lesssim C(\ell) \frac{1}{v^{\ell+1}},\quad \ell\geq2.
\end{align}
Moreover, these bounds are sharp. This can be seen from the asymptotic behaviour of the transmission coefficient $T$ for low frequency, giving for $|\omega|\to 0$,
\begin{align}
    T\sim c(\ell) \omega^{\ell+1}.\footnotemark
\end{align}
\footnotetext{See for instance \cite{DSS2}, \cite{Page76}}
Our treatment of scattering for the Regge--Wheeler equation leads to analogous statements for the Teukolsky equations of spins $\pm2$. We then extend our result to the case of linearised gravity by constructing an initial data set that is normalised to the "initial data gauge" introduced in \cite{DHR16} in the region $u\geq0$, $v\geq0$. We now give a preliminary statement of our results, organised in this introduction to Theorems A and B:
\begin{namedtheorem}[Theorem A] 
    For the Regge--Wheeler equation, there exists a space $\RWspace$ of radiation fields supported on $v\geq0$, such that for any $\uppsi_{\hp}\in\RWspace$, there exists a unique solution $\Psi$ in the finite energy class such that
    \begin{align}
        \Psi|_{\hp}=\uppsi_{\hp},
    \end{align}
    and such that
    \begin{align}
        \Psi|_{v\leq0}=0.
    \end{align}
    The space $\RWspace$ admits elements with polynomial decay along $\hp$ and unrestricted support over spherical harmonics. 
    Moreover, $\Psi$ is extendible across the future event horizon in $H^1_{{loc}}$.
    Analogous existence, uniqueness, and regularity statements hold for the Teukolsky equations of spins $\pm2$ with respective spaces of radiation fields $\mathcal{E}_{\hp}^{\pm2}$.
\end{namedtheorem}
\begin{namedtheorem}[Theorem B]
    There exists a space $\mathcal{E}_{\hp}$ of radiation fields supported on $v\geq0$ such that for any $\xlins_{\hp}$ with $v^j\xlins_{\hp}, v^j\partial_v\xlins_{\hp}\in\mathcal{E}_{\hp}$ for $j=0,1,2$, there exists a unique solution $\mathscr{S}$ to \fullsystem, supported on $\ell\geq2$, in the region $\{(u,v,\theta^A);u\geq0,v\geq0\}$ such that $\Omega\xlin$ attains $\xlins_{\hp}$ as its trace along $\hp$, the components $\alins$, $\ablins$ of $\mathscr{S}$ extend to the full exterior as solutions to the Teukolsky equations of spins $\pm2$ respectively and satisfying the conclusions of Theorem A and the Teukolsky--Starobinsky identities, and such that the initial data gauge of Definition \ref{def of initial data gauge} is satisfied on the hypersurfaces $\{u=0, v\geq0\}\cup \{v=0, u\geq0\}$. Finally, the components of $\mathscr{S}$ are extendible across $\hp$ as $H^1_{loc}$ tensor fields.
\end{namedtheorem}
Theorems \ref{RW thm}--\ref{linearised gravity thm} contain the precise statements of Theorems A and B above.

Finally, note that we refrain from normalising our gauge near future null infinity to the Bondi gauge since this may entail a loss of regularity at the future event horizon (see Remark 9.10 of \cite{M2050}), though we remark that it is immediate to transition from the initial data gauge used here to a future Bondi-normalised gauge. The transition to a future Bondi-normalised gauge is discussed in Section 9.4 of \cite{M2050}.

\section{Preliminaries}
\subsection{The Fourier transform}
Our sign convention for the Fourier transform is
\begin{align}
    \mathcal{F}[f](k)=\hat{f}(k)=\int_{-\infty}^\infty e^{ikx}f(x)dx,\qquad {f}(x)=\frac{1}{2\pi}\int_{-\infty}^\infty e^{-ikx}\hat{f}(k)dk=\mathcal{F}^{-1}[\hat{f}](x).
\end{align}
\subsection{The Schwarzschild spacetime}
Recall the Schwarzschild spacetime in Kruskal coordinates
\begin{align}
    \mathscr{M}=\{(U,V,\theta^A)\in(-\infty,0]\times [0,\infty)\times S^2\},
\end{align}
equipped with the metric
\begin{align}\label{metric Kruskal}
    ds^2=-\frac{32M^3}{r(U,V)}e^{-\frac{r(U,V)}{2M}}dUdV+r(U,V)^2\mathring{\gamma}_{AB}d\theta^A d\theta^B,
\end{align}
where $\mathring{\gamma}_{AB}$ denotes the metric on the unit round sphere. Here, $r$ is defined by $-UV=\left(\frac{r}{2M}-1\right)e^{\frac{r}{2M}}$. We may parametrise the region $\{U<0, V>0\}$ using the Schwarzschild coordinate system $(t,r,\theta^A)\in (-\infty,\infty)\times (2M,\infty)\times S^2$, in which the metric reads
\begin{align}
    ds^2=-\Omega^2dt^2+\Omega^{-2}dr^2+r^2\mathring{\gamma}_{AB}d\theta^Ad\theta^B,\qquad \Omega^2:=1-\frac{2M}{r}. 
\end{align}
In Eddington--Finkelstein double null coordinates,
\begin{align}\label{EF null coordinates}
    u=\frac{1}{2}(t-r_*),\qquad\qquad\qquad v=\frac{1}{2}(t+r_*),
\end{align}
\begin{align}
    r_*=r+2M\log\left(\frac{r}{2M}-1\right),
\end{align}
the metric reads
\begin{align}\label{DNGSchw}
    ds^2=-4\Omega^2dudv+r(u,v)^2(d\theta^2+\sin^2\theta d\phi^2).
\end{align}
\subsection{Hodge-type operators on $S^2$}
In this section, we recall the Hodge-type operators on the unit sphere. Let $\gamma_{AB}$ denote the metric on the round sphere of radius $r$, $\sln$ denote its Levi--Civita connection, $\slno$ denote the same when $r=1$. For a $1$-form field on $S^2$, define
\begin{align}
    \fancyd_1 \xi:=(\divr\xi,\curlr \xi)=(\gamma^{AB}\sln_A\xi_B, \epsilon^{AB}\sln_A\xi_B),
\end{align}
where $\epsilon_{AB}$ denotes the volume form on $S^2$ with radius $r$. We define $\fancydstar_1$ to be the $L^2(S^2)$ dual of $\fancyd_1$, taking functions $f,g$ and giving
\begin{align}
    \fancydstar_1(f,g)=-\sln_A f+\epsilon_{AB}\sln^B g.
\end{align}
For a rank $(2,0)$ tensor $\Xi$ that is symmetric and tracefree, we define
\begin{align}
    \fancyd_2\Xi=\sln_A\Xi^{A}{}_{B}.
\end{align}
We define $\fancydstar_2$ to be the $L^2(S^2)$ dual of $\fancyd_2$, taking a $1$-form $\xi$ to
\begin{align}\label{def of 1 to 2 spin}
    (\fancydstar_2\xi)_{AB}=-\frac{1}{2}\left(\slashednabla_A\xi_B+\slashednabla_B\xi_A-\slashed{g}_{AB}\divr\xi\right).
\end{align}
The operator $\fancydring_1$ denotes $\fancyd_1$ on a sphere of radius $r=1$, and $\fancydring_2$, $\fancydstarring_1$, $\fancydstarring_2$ are similarly defined. Note that
\begin{align}
\begin{split}
    \fancydring_1=r\fancyd_1,\qquad\qquad\fancydstarring_1=r\fancydstar_1,\\
    \fancydring_2=r\fancyd_2,\qquad\qquad\fancydstarring_2=r\fancydstar_2.
\end{split}
\end{align}
Let $\lap$ be the Laplacian on the sphere of radius $r$, $\lap:=\sln^A\sln_A$. Denote by $\lapo$ the Laplacian on the unit sphere, and note that $\lapo=r^2\lap$. The operators $\fancyd_1,\fancyd_2,\fancydstar_1,\fancydstar_2$ can be combined to give
\begin{align}\label{D1 D2 into Laplacians}
\begin{split}
    &-2r^2\fancydstar_2\fancyd_2=\mathring{\slashed{\Delta}}-2\qquad\qquad-r^2\fancydstar_1\fancyd_1=\mathring{\slashed{\Delta}}-1\\
    &-2r^2\fancyd_2\fancydstar_2=\mathring{\slashed{\Delta}}+1\qquad\qquad -r^2\fancyd_1\fancydstar_1=\mathring{\slashed{\Delta}}.
\end{split}
\end{align}
Note in particular:
\begin{align}
\begin{split}
    2r^4\fancydstar_2\fancydstar_1\fancyd_1\fancyd_2&=-2r^2\fancydstar_2\left(\mathring{\slashed{\Delta}}-1\right)\fancyd_2=2r^2\fancydstar_2\left(2+2r^2\fancyd_2\fancydstar_2\right)\fancyd_2\\&=4r^2\fancydstar_2\fancyd_2+\left(-2r^2\fancydstar_2\fancyd_2\right)^2=\mathcal{A}_2\left(\mathcal{A}_2-2\right),
\end{split}
\end{align}
where, following \cite{Mas20}, we use the notation 
\begin{align}
    \mathcal{A}_2:=-2r^2\fancydstar_2\fancyd_2=\mathring{\slashed{\Delta}}-2.
\end{align}
We note the following standard results (see \cite{DHR16} for a detailed exposition):
\begin{proposition}
Let $\xi$ be a smooth $S^2_{u,v}$ 1-form. We have the following identities:
\begin{align}\label{D1 controls 1 derivative}
    \int_{S^2_{u,v}}\dw\,\left[|\slashednabla\xi|^2+K|\xi|^2\right]=\int_{S^2_{u,v}}\dw\, |\fancyd_1\xi|^2,
\end{align}
\begin{align}\label{D1D1 controls 2 derivatives}
    \int_{S^2_{u,v}}\dw\,\left[|\slashed{\Delta}\xi|^2+K^2|\xi|^2+2K|\slashednabla\xi|^2\right]=\int_{S^2_{u,v}}\dw\,|\fancydstar_1\fancyd_1\xi|^2.
\end{align}
\end{proposition}
\begin{proposition}
Let $\Xi$ be a smooth symmetric traceless $S^2_{u,v}$ 2-tensor. We have the following identities:
\begin{align}\label{D2 controls 1 derivative}
    \int_{S^2_{u,v}}\sin\theta d\theta d\phi\left[ |\slashednabla\Xi|^2+2K|\Xi|^2\right]=2\int_{S^2_{u,v}} \sin\theta d\theta d\phi |\fancyd_2 \Xi|^2,
\end{align}
\begin{align}\label{A2 controls 2 derivatives}
    \int_{S^2_{u,v}}\sin\theta d\theta d\phi\left[\frac{1}{4}|\slashed{\Delta}\Xi|^2+K^2|\Xi|^2 +K|\slashednabla\Xi|^2\right]=\int_{S^2_{u,v}} \sin\theta d\theta d\phi |\fancydstar_2\fancyd_2 \Xi|^2,
\end{align}
where $K=\frac{1}{r^2}$ is the Gaussian curvature of $S^2_{u,v}$. 
\end{proposition}
\begin{proposition}\label{2-forms on S^2}
    Let $\Xi$ be a smooth symmetric traceless $S^2_{u,v}$-tangent 2-tensor field. Then there exists a unique pair $(f,g)$ of scalar functions supported on $\ell\geq2$ such that
    \begin{align}
        \Xi=r^2\fancydstar_2\fancydstar_1(f,g).
    \end{align}
\end{proposition}

\begin{proposition}\label{1-forms on S^2}
    Let $\xi$ be a smooth $S^2_{u,v}$-tangent 1-form. Then $\xi$ can be decomposed into
    \begin{align}
        \xi=\xi_{\ell=1}+\xi_{\ell\geq2},
    \end{align}
    where $\xi_{\ell\geq2}$ can be written as
    \begin{align}
        \xi_{\ell\geq2}=r\fancydstar_1(f,g)
    \end{align}
    for a unique pair $(f,g)$ of scalar functions supported on $\ell\geq2$, and $\xi_{\ell=1}$ is such that the scalars
    \begin{align}
        \slashed{div}\xi_{\ell=1}, \slashed{curl}\xi_{\ell=1}
    \end{align}
    are supported on $\ell=1$.
\end{proposition}
\begin{lemma}
Let 
\begin{align}
    \mathcal{T}=r^2\fancydstar_2\fancydstar_1.
\end{align}
The kernel of $\mathcal{T}$ on $C^\infty(S^2)\times C^\infty(S^2)$ consists of pairs $(f,g)$ supported on $\ell=0,1$.
\end{lemma}
As a consequence, we have
\begin{lemma}
Let $\Xi$ be a smooth $S^2_{u,v}$-tangent symmetric traceless 2-tensor field. There exists a unique smooth $S^2_{u,v}$-tangent 1-form $\xi$ that is supported on $\ell\geq2$ such that
\begin{align}
    \fancydstar_2\xi=\Xi.
\end{align}
\end{lemma}

The above reductions of $S^2_{u,v}$-tangent 1-forms and symmetric traceless 2-tensors into scalar functions on $S^2$ can be used to obtain the following Poincar\'e type inequalities:
\begin{lemma}\label{poincaresection}
Let $\Xi$ be a smooth symmetric traceless $S^2_{u,v}$ 2-tensor. Then we have
\begin{align}\label{poincare}
    2K\int_{S^2_{u,v}}\sin\theta d\theta d\phi|\Xi|^2\leq \int_{S^2_{u,v}} \sin\theta d\theta d\phi|\slashednabla \Xi|^2
\end{align}
\end{lemma}
\begin{lemma}\label{scalar poincare}
    Let $(f_1,f_2)$ be a pair of scalar functions supported on $\ell\geq2$. Then we have
    \begin{align}\label{scalar poincare estimate}
        \sum_{i=0}^2 \int_{S^2_{u,v}}\sin\theta d\theta d\phi\,\left(|\mathring{\slashednabla}^if_1|^2+|\mathring{\slashednabla}^if_2|^2\right)\lesssim \int_{S^2_{u,v}}\sin\theta d\theta d\phi\,|\fancydstarring_2\fancydstarring_1(f_1,f_2)|^2
    \end{align}
\end{lemma}
\section{The linearised Einstein equations on the Schwarzschild exterior}
We recall the linearisation of the Einstein equations in a double null gauge on a Schwarzschild background, and refer the reader to \cite{Mas20} and \cite{DHR16} for the details.

\begin{itemize}
    \item The transport equations governing the linearised metric components:
    \begin{alignat*}{2}
        \refstepcounter{equation}\latexlabel{metric transport in 4 direction trace}
        \refstepcounter{equation}\latexlabel{metric transport in 4 direction traceless}
        \refstepcounter{equation}\latexlabel{metric transport in 3 direction trace}
        \refstepcounter{equation}\latexlabel{metric transport in 3 direction traceless}
        \refstepcounter{equation}\latexlabel{partial_u b}
        \partial_v\tr\glin\,=\,2\otx-2\divr\bmlin\,,&\qquad &&\nablav\, \glinh\,=\,2\Omega\xlin+2\fancydstar_2\bmlin\,,\;\;\;
        \tag{\ref{metric transport in 4 direction trace},\;\ref{metric transport in 4 direction traceless}} 
        \\[9pt]
        \partial_u\tr\glin\,=\,2\otxb\,,&\qquad &&\nablau\,\glinh\,=\,2\Omega\xblin\,,\;\;\;
        \tag{\ref{metric transport in 3 direction trace},\;\ref{metric transport in 3 direction traceless}}
        \\[9pt]
        \partial_u\,\bmlin\,&=\,2\Omega^2\Big(\elin&&-\eblin\Big)\,,
        \tag{\ref{partial_u b}}
    \end{alignat*}
    \begin{equation*}
        \refstepcounter{equation}\latexlabel{partial v Olin}
        \refstepcounter{equation}\latexlabel{partial u Olin}
        \refstepcounter{equation}\latexlabel{elin eblin Olin}
        \qquad\qquad\partial_v\left(\frac{\Olino}{\Omega}\right)\,=\,\olin,\qquad\qquad \partial_u\left(\frac{\Olino}{\Omega}\right)\,=\,\olinb,\qquad\qquad \elin_A+\eblin_A=2\slashednabla_A\left(\frac{\Olino}{\Omega}\right),
        \tag{\ref{partial v Olin},\;\ref{partial u Olin},\;\ref{elin eblin Olin}}
    \end{equation*}
    \\[1pt]
    \item The equations governing the linearised connection coefficients:\\
    \begin{equation} \label{D4TrChiBar}
\partial_v\; r\otxb=2\Omega^2\left(\divr\; r\,\eblin+r\,\rlin -\frac{4M}{r^2}\,\frac{\Olino}{\Omega}\right)+\Omega^2\,\otx,
\end{equation}

\begin{equation}\label{D3TrChi}
\partial_u\; r\otx=2\Omega^2\left(\divr\; r\,\elin+r\,\rlin-\frac{4M}{r^2}\,\frac{\Olino}{\Omega}\right) -\Omega^2\, \otxb,
\end{equation}

\begin{alignat*}{2}
    \refstepcounter{equation}\latexlabel{D4TrChi}
    \refstepcounter{equation}\latexlabel{D3TrChibar}
    \refstepcounter{equation}\latexlabel{D4Chihat}
    \refstepcounter{equation}\latexlabel{D3Chihatbar}
    \qquad\qquad\partial_v\left[\frac{r^2}{\Omega^2}\otx\right]=4r\olin\,,&\qquad\qquad &&\partial_u\left[\frac{r^2}{\Omega^2}\otxb\right]=-4r\olinb\,,
    \tag{\ref{D4TrChi},\;\ref{D3TrChibar}}
    \\[10pt]
    \qquad\qquad\nablav\,\frac{r^2\xlin}{\Omega}\,=\,-r^2\alin\,,\;\;&\qquad\qquad &&\;\;\;\nablau\,\frac{r^2\xblin}{\Omega}\,=\,-r^2\ablin\,,
    \tag{\ref{D4Chihat},\;\ref{D3Chihatbar}}
\end{alignat*}

\begin{equation}\label{D3Chihat}
\nablau\; r\Omega\,\xlin\,=\,-2r\fancydstar_2 \,\Omega^2 \,\elin\,-\,\Omega^2 \left(\Omega\, \xblin\right),
\end{equation}

\begin{equation}\label{D4Chihatbar}
\nablav\;r\Omega\,\xblin\,=\,-2r\fancydstar_2\,\Omega^2\,\eblin\,+\,\Omega^2\left(\Omega\,\xlin\right),
\end{equation}

\begin{equation*}
    \refstepcounter{equation}\latexlabel{D3etabar}
    \refstepcounter{equation}\latexlabel{D4eta}
    \qquad\qquad\nablau\,r\,\eblin\,=\,r\Omega\,\bblin-\,\Omega^2\elin\,,\qquad\qquad \nablav\,r\,\elin\,=\,-r\Omega\,\blin+\Omega^2\,\eblin\,,
    \tag{\ref{D3etabar},\;\ref{D4eta}}
\end{equation*}

\begin{equation*}
    \refstepcounter{equation}\latexlabel{D4etabar}
    \refstepcounter{equation}\latexlabel{D3eta}
    \qquad\qquad\nablav\,r^2\,\eblin\,=\,2r^2\slashednabla \olin\,+\,r^2\Omega\,\blin\,,\qquad\qquad \nablau\,r^2\,\elin\,=\,2r^2\slashednabla\olinb\,-\,r^2\Omega\,\bblin\,,
    \tag{\ref{D4etabar},\;\ref{D3eta}}
\end{equation*}

\begin{equation}\label{transport equation of little omega}
\partial_v \overone{\underline\omega}=-\Omega^2\left(\overone{\rho}-\frac{4M}{r^3}\frac{\overone{\Omega}}{\Omega}\right)=\partial_u \overone{\omega}
\end{equation}\\[1pt]

\item The equations governing the curvature components:

\begin{alignat*}{2}
 \refstepcounter{equation}\latexlabel{Bianchi+2}
    \refstepcounter{equation}\latexlabel{Bianchi-2}
    \refstepcounter{equation}\latexlabel{Bianchi+1a}
    \refstepcounter{equation}\latexlabel{Bianchi-1a}
    \refstepcounter{equation}\latexlabel{Bianchi+1b}
    \refstepcounter{equation}\latexlabel{Bianchi-1b}
    \refstepcounter{equation}\latexlabel{Bianchi+0}
    \refstepcounter{equation}\latexlabel{Bianchi-0}
    \refstepcounter{equation}\latexlabel{Bianchi+0*}
    \refstepcounter{equation}\latexlabel{Bianchi-0*}
    \nablau \,r\Omega^2\,\alin\,=\,-2r\fancydstar_2\Omega^2\Omega\,\blin+\frac{6M\Omega^2}{r^2}\Omega\,\xlin\,,&\qquad\qquad &&\nablav \,r\Omega^2\,\ablin\,=\,2r\fancydstar_2\Omega^2\Omega\,\bblin+\frac{6M\Omega^2}{r^2}\Omega\,\xblin\,,
    \tag{\ref{Bianchi+2},\;\ref{Bianchi-2}}
    \\[6pt]\qquad\qquad\qquad\nablav\,\frac{r^4\blin}{\Omega}\,=\,r\divr\,r^3\alin\,,&\qquad\qquad\quad &&\nablau\,\frac{r^4\bblin}{\Omega}\,=\,-r\divr\,r^3\ablin\,,
    \tag{\ref{Bianchi+1a},\;\ref{Bianchi-1a}}
    \\[18pt]
    \nablav\,r^2\Omega\,\bblin=r\fancydstar_1(r\Omega^2\,\rlin,r\Omega^2\,\slin)\,+\,\frac{6M\Omega^2}{r}\,\eblin\,,&\qquad\qquad &&\nablau\,r^2\Omega\,\blin=r\fancydstar_1(-r\Omega^2\,\rlin,r\Omega^2\,\slin)\,-\,\frac{6M\Omega^2}{r}\,\elin\,,
     \tag{\ref{Bianchi+1b},\;\ref{Bianchi-1b}}
     \\[8pt]
     \partial_v\,r^3\rlin\,=\,r\divr\,r^2\Omega\,\blin\,+\,3M\,\otx\,,&\qquad\qquad&&\partial_u\,r^3\rlin\,=-\,r\divr\,r^2\Omega\,\bblin\,+\,3M\,\otxb\,,
     \tag{\ref{Bianchi+0},\;\ref{Bianchi-0}}
     \\[6pt]
     \partial_v\,r^3\slin\,=\,-r\curlr\,r^2\Omega\,\blin\,,&\qquad\qquad&&\partial_u\,r^3\slin\,=-\,r\curlr\,r^2\Omega\,\bblin\,,
     \tag{\ref{Bianchi+0*},\;\ref{Bianchi-0*}}
\end{alignat*}

\item The linearised Codazzi equations

\begin{alignat*}{2}
    \refstepcounter{equation}\latexlabel{elliptic equation 1}
    \refstepcounter{equation}\latexlabel{elliptic equation 2}
    \refstepcounter{equation}\latexlabel{elliptic equation 3 and 4}
    &\divr\,\xblin\,=\,\frac{\Omega}{r}\,\elin\,+\,\bblin\,+\,\frac{1}{2\Omega}\,\slashednabla\,\otxb\,,&&\tag{\ref{elliptic equation 1}}
    \\[10pt]
    &\divr\,\xlin\,=\,-\frac{\Omega}{r}\,\eblin\,-\,\blin\,+\,\frac{1}{2\Omega}\,\slashednabla\,\otx\,,&&\tag{\ref{elliptic equation 2}}
    \\[12pt]
    \curlr&\,\elin\,=\,\slin\qquad\qquad\qquad\qquad \curlr\,\eblin\,=\,-&&\slin,\tag{\ref{elliptic equation 3 and 4}}
\end{alignat*}

and the linearised Gauss equation
\begin{align}\label{Gauss}
\Klin&\,=\,-\,\rlin\,-\frac{1}{2r}\left(\overone{\Omega\tr\underline\chi}-\overone{\Omega\tr\chi}\right)-\frac{2\Omega}{r^2}\;\Olino.
\end{align}
\end{itemize}
Here, $\glinh$, $\xlin$, $\xblin$, $\alin$, $\ablin$ are symmetric traceless $S^2_{u,v}$-tangent tensor fields, $\bmlin$, $\elin$, $\eblin$, $\blin$, $\bblin$ are $S^2_{u,v}$-tangent $1$-form fields, and $\glinto$, $\Olino$, $\olin$, $\olinb$, $\otx$, $\otxb$, $\rlin$, $\slin$ are scalar fields. The linearised Gaussian curvature $\overone{K}$ is given by
    \begin{align}\label{Formula for K}
        \Klin[\,\glin\,]:=-\left(\frac{1}{4}{\slashed\Delta}+\frac{1}{2r^2}\right)\tr_{\slashed{g}}\glin+\frac{1}{2}\slashed{div}\slashed{div}\overone{\hat{\slashed{g}}}.
    \end{align}
\subsection{The Teukolsky and Regge--Wheeler equations and the Teukolsky--Starobinsky identities}
Recall that if $\alin$, $\ablin$ belong to a solution of the system of linearised Einstein equations above, then they satisfy the Teukolsky equations of spin $\pm2$ \cite{DHR16}, \cite{Mas20}:
\begin{align}\label{T+2}
\frac{\Omega^2}{r^2}\nablav \frac{r^4}{\Omega^4}\nablau r\Omega^2\alin=-2r^2\fancydstar_2\fancyd_2 r\Omega^2\alin-\frac{6M}{r}r\Omega^2\alin,
\end{align}
\begin{align}\label{T-2}
\frac{\Omega^2}{r^2}\nablau \frac{r^4}{\Omega^4}\nablav r\Omega^2\ablin=-2r^2\fancydstar_2\fancyd_2 r\Omega^2\ablin-\frac{6M}{r}r\Omega^2\ablin.
\end{align}
Assume $\al$, $\alb$ satisfy \eqref{T+2} and \eqref{T-2} respectively. Take
\begin{alignat}{2}
     r^3\Omega \psi&:=\frac{r^2}{\Omega^2}\nablau r\Omega^2\alpha,\qquad\qquad\Psi&&:=\frac{r^2}{\Omega^2}\nablau r^3\Omega \psi=\left(\frac{r^2}{\Omega^2}\nablau\right)^2 r\Omega^2\alpha,\label{hier}\\
     r^3\Omega \underline\psi&:=\frac{r^2}{\Omega^2}\nablav r\Omega^2\underline\alpha,\qquad\qquad\underline\Psi&&:=\frac{r^2}{\Omega^2}\nablav r^3\Omega \underline\psi=\left(\frac{r^2}{\Omega^2}\nablav\right)^2 r\Omega^2\underline\alpha.\label{hier'}
\end{alignat} 
Then $\Psi$, $\Psib$ satisfy
\begin{align}\label{RW}
    \nablav\nablau\Psi-\Omega^2\slashed{\Delta}\Psi+\frac{\Omega^2}{r^2}(3\Omega^2+1)\Psi=0.
\end{align}
Equation \eqref{RW} is the Regge--Wheeler equation. To see this, let $\Psi=-2\fancydstarring_2
\fancydstarring_1(f_1,f_2)$. Then $f_1, f_2$ satisfy
\begin{align}\label{scalar RW}
    \partial_u\partial_v f-\Omega^2\lap f-\frac{6M\Omega^2}{r^3}f=0.
\end{align}
Equation \eqref{scalar RW} above is the more familiar scalar form of the Regge--Wheeler equation.

For $\xi$ an $S^2$ one-form field, define
\begin{align}
    \overline{\fancyd}_1\xi=(\divr\xi,-\curlr\xi).
\end{align}
For the components $\alin$, $\ablin$ of a solution to \fullsystem, the following identities hold:

\begin{align}
\frac{\Omega^2}{r^2}\Omega\slashed{\nabla}_3 \frac{r^2}{\Omega^2}\Omega\slashed{\nabla}_3\overone\Psi-2r^4\slashed{\mathcal{D}}^*_2\slashed{\mathcal{D}}^*_1\overline{\slashed{\mathcal{D}}}_1\slashed{\mathcal{D}}_2 r\Omega^2\overone{\underline\alpha}-6M\left[\Omega\slashed{\nabla}_4+\Omega\slashed{\nabla}_3\right]r\Omega^2\overone{\underline\alpha}=0, \label{eq:227}\\
\frac{\Omega^2}{r^2}\Omega\slashed{\nabla}_4 \frac{r^2}{\Omega^2}\Omega\slashed{\nabla}_4\overone{\underline\Psi}-2r^4\slashed{\mathcal{D}}^*_2\slashed{\mathcal{D}}^*_1\overline{\slashed{\mathcal{D}}}_1\slashed{\mathcal{D}}_2 r\Omega^2\overone\alpha+6M\left[\Omega\slashed{\nabla}_4+\Omega\slashed{\nabla}_3\right]r\Omega^2\overone\alpha=0.\label{eq:228}
\end{align}
Equations \eqref{eq:227} and \eqref{eq:228} are the Teukolsky--Starobinsky identities.
\section{Precise statement of results}
\subsection{Definition of spaces of radiation fields on $\hp$}
Throughout this section, we take
\begin{align}\label{def of Lambda}
    \Lambda:=(\ell-1)\ell(\ell+1)(\ell+2)
\end{align}
\begin{defin}
    Define $W(\omega,\ell)$ by
    \begin{align}
        W(\omega,\ell)=\begin{cases} 
         \left(\frac{4e(\ell+1)}{M|\omega|}\right)^{2(\ell+1)}\qquad &\omega\in\left[-\frac{1}{2M}(\ell+1),\frac{1}{2M}(\ell+1)\right]\\
          1 \qquad &\text{ otherwise }.
        \end{cases}
    \end{align}
\end{defin}
\begin{defin}
    Define $\RWspace$ to be the space of functions $f\in L^2(\hp)$ with support on $v\geq0$, and with vanishing spherical harmonic components for $\ell=0,1$, such that
    \begin{align}
        \|f\|_{\RWspace}<\infty,
    \end{align}
    where
    \begin{align}
    \begin{split}
         \|f\|_{\RWspace}^2:=\sum_{\ell=2}^{\infty}\sum_{m=-\ell}^{\ell}\int_{-\infty}^{\infty}d\omega\;\Lambda\omega^2W(\omega,\ell)|\hat{f}_{\ell m}|^2.
    \end{split}
    \end{align}
\end{defin}
\begin{remark}
    Note that $f\in \RWspace$ implies $f, \partial_vf\in L^2(\hp)$.
\end{remark}
\begin{defin}
    Define $\mathcal{E}_{\hp}^{+2}$ to be the space of functions $f\in L^2(\hp)$ with support on $v\geq0$, and with vanishing spherical harmonic components for $\ell=0,1$, such that 
    \begin{align}\label{momentum condition on +2}
        \int_{0}^{\infty}d\bar{v}\, e^{-\frac{\overline{v}}{2M}}f(\bar{v})=0,
    \end{align}
    and such that
    \begin{align}
        \|f\|_{\plustwospace}<\infty,
    \end{align}
    where
    \begin{align}
        \|f\|_{\plustwospace}^2:=&(2M)^2\sum_{\ell=2}^{\infty}\sum_{m=-\ell}^{\ell}\int_{-\infty}^{\infty}d\omega \Lambda W(\omega,\ell)\frac{\Lambda^2+36M^2\omega^2}{\frac{1}{4M^2}+\omega^2}|\hat{f}_{\ell m}|^2.
    \end{align}
\end{defin}
\begin{remark}
    Condition \ref{momentum condition on +2} is equivalent to having the trace of $\Omega\xlin$ on $\hp$ supported for $v\geq0$.
\end{remark}
\begin{defin}
    Define $\mathcal{E}_{\hp}^{-2}$ to be the space of functions $f\in L^2(\hp)$ with support on $v\geq0$, and with vanishing spherical harmonic components for $\ell=0,1$, such that
    \begin{align}
        \|f\|_{\minustwospace}<\infty,
    \end{align}
    where
    \begin{align}
    \|f\|_{\minustwospace}^2
        :=&(2M)^6\sum_{\ell=2}^{\infty}
        \sum_{m=-\ell}^{\ell}
        \int_{-\infty}^{\infty}d\omega\;
        \Lambda\omega^2W(\omega,\ell)\times (1+4M^2\omega^2)(4+4M^2\omega^2)
        |\hat{f}_{\ell m}|^2.
\end{align}
\end{defin}
\begin{defin}
    Define $\mathcal{E}_{\hp}$ to be the space of functions $f\in L^2(\hp)$ with support on $v\geq0$, and with vanishing spherical harmonic components for $\ell=0,1$, such that
    \begin{align}
        \|f\|_{\mathcal{E}_{\hp}}<\infty,
    \end{align}
    where
    \begin{align}
        \|f\|_{\mathcal{E}_{\hp}}^2:=(2M)^2\sum_{\ell=2}^{\infty}\sum_{m=-\ell}^{\ell}\int_{-\infty}^{\infty}d\omega\;\Lambda W(\omega,\ell)(\Lambda^2+36M^2\omega^2)\left|\hat{f}_{\ell m}\right|^2.
    \end{align}
\end{defin}
\begin{remark}
    We adopt the abuse of notation that if $\Xi=-2\fancydstarring_2\fancydstarring_1(f,g)$ and if $f, g$ are in $\RWspace$, then we say that $\Xi\in \RWspace$. The same goes for $\plustwospace$, $\minustwospace$, $\mathcal{E}_{\hp}$.
\end{remark}
\subsection{Statement of main theorems}
\begin{thm}\label{RW thm}
    Assume $\uppsi_{\hp}=-2\fancydstarring_2\fancydstarring_1(f_1,f_2)$ with $f_1, f_2\in \RWspace$. Then there exists a unique solution $\Psi$ to \eqref{RW} such that
    \begin{align}
        \Psi|_{\hp}=\uppsi_{\hp},\qquad \Psi|_{\hm}=0. 
    \end{align}
    Moreover, $\Psi$ is extendible in $H^1_{loc}$ to the region $U>0$.
\end{thm}
\begin{thm}\label{plus two thm}
    Assume $\upalpha_{\hp}=-2\fancydstarring_2\fancydstarring_1(f_1,f_2)$ with $f_1, f_2\in \plustwospace$. Then there exists a unique solution $\al$ to \eqref{T+2} such that
    \begin{align}
        \Omega^2\al|_{\hp}=\upalpha_{\hp},\qquad \Omega^{-2}\al|_{\hm}=0. 
    \end{align}
    Moreover, $\Omega^{-2}\partial_u\Omega^2\al$ is extendible in $L^2_{loc}$ to the region $U>0$.
\end{thm}
\begin{thm}\label{minus two thm}
    Assume $\underline{\upalpha}_{\hp}=-2\fancydstarring_2\fancydstarring_1(f_1,f_2)$ with $f_1, f_2\in \minustwospace$. Then there exists a unique solution $\alb$ to \eqref{T-2} such that
    \begin{align}
        \Omega^{-2}\alb|_{\hp}=\underline{\upalpha}_{\hp},\qquad \Omega^2\alb|_{\hm}=0. 
    \end{align}
    Moreover, $\Omega^{-2}\alb$ is extendible in $H^1_{loc}$ to the region $U>0$.
\end{thm}
\begin{defin}\label{def of initial data gauge}
    A solution $\mathscr{S}$ to \fullsystem in the region $\mathscr{M}\cap\{u\geq0, v\geq0\}$ is said to be in the initial data gauge if 
    \begin{align}
        \olin|_{u=0}=0,\qquad  \olinb|_{v=0}=0,\qquad \bmlin|_{u=0}=0,
    \end{align}
    \begin{align}
        \rlin+\divr\eta|_{v=0, u=\infty}=0,\qquad \trx|_{v=0, u=\infty}=0,\qquad \Omega^{-2}\trxbar|_{v=0, u=\infty}=0.
    \end{align}
    \begin{align}
        \lim_{v\longrightarrow\infty} r^2\Klin|_{u=0}=0,\qquad         \lim_{v\longrightarrow\infty} \fancydstarring_2\fancydring_2\glinh|_{u=0}=0.
    \end{align}
\end{defin}
\begin{thm}\label{linearised gravity thm}
    Let $\xlins_{\hp}$ be such that $v^j\xlins_{\hp}, v^j\partial_v\xlins_{\hp}\in\mathcal{E}_{\hp}$ for $j=0,1,2$. Then there exists a unique solution $\mathscr{S}$ to \fullsystem in the region $\mathscr{M}\cap\{u\geq0, v\geq0\}$, supported on $\ell\geq2$ and satisfying the initial data gauge according to Definition \ref{def of initial data gauge}, such that
    \begin{align}
        \Omega\xlin|_{\hp\cap\{v\geq0\}}=\xlins_{\hp},
    \end{align}
    and such that $\alin$ and $\ablin$ extend as solutions to \eqref{T+2}, \eqref{T-2} respectively to all of $\mathscr{M}$ such that $\Omega^2\alin|_{\hp, v\leq0}=0$ and such that \eqref{eq:227} and \eqref{eq:228} hold, with 
    \begin{align}
        \Omega^2\ablin|_{\hm}=0,\qquad \Omega^{-2}\ablin|_{\hp}\in\minustwospace.
    \end{align}
    Moreover, the components of $\mathscr{S}$ are extendible in $H^1_{loc}$ across $\hp$.
\end{thm}

\section{The scattering theory of the Regge--Wheeler equation}
The following result was proven in \cite{Mas20} for the Regge--Wheeler equation \eqref{RW}:
\begin{thm}\label{physical space scattering mas20}
    Let $\mathcal{E}_{\mathscr{H}^{\pm}}^{T}$,  $\mathcal{E}_{\mathscr{I}^{\pm}}^{T}$ be the closures of the space of smooth, compactly supported symmetric, tracefree, rank $(2,0)$ $S^2$ tensor fields, under the respective norms
    \begin{align}
        \|\uppsi\|_{\mathcal{E}_{\mathscr{H}^{+}}^{T}}^2=\int_{\hp}\sin\theta d\bar{v}d\theta d\phi \,|\partial_v\uppsi|^2,\qquad \|\uppsi\|_{\mathcal{E}_{\mathscr{H}^{-}}^{T}}^2=\int_{\hm}\sin\theta d\bar{u}d\theta d\phi \,|\partial_u\uppsi|^2,
    \end{align}
    \begin{align}
        \|\uppsi\|_{\mathcal{E}_{\mathscr{I}^{+}}^{T}}^2=\int_{\scrip}\sin\theta d\bar{u}d\theta d\phi \,|\partial_u\uppsi|^2,\qquad \|\uppsi\|_{\mathcal{E}_{\mathscr{I}^{-}}^{T}}^2=\int_{\scrim}\sin\theta d\bar{v}d\theta d\phi \,|\partial_v\uppsi|^2.
    \end{align}
    For $(\uppsi_{\hp},\uppsi_{\scrip})\in \mathcal{E}_{\mathscr{H}^{+}}^{T}\oplus \mathcal{E}_{\mathscr{I}^{+}}^{T}$, there exists a unique solution $\Psi$ to \eqref{RW} such that 
    \begin{align}\label{how solution attians future}
        \Psi|_{\hp}=\uppsi_{\hp},\qquad \lim_{v\longrightarrow\infty}\int_{u_1}^{u_2}\int_{S^2}d\bar{u}\sin\theta d\theta d\phi \,|\partial_u\uppsi-\partial_u\uppsi_{\scrip}|^2=0.
    \end{align}
    The solution $\Psi$ induces radiation fields $\uppsi_{\hm}\in\mathcal{E}_{\mathscr{H}^{-}}^{T}$, $\uppsi_{\scrim}\in\mathcal{E}_{\mathscr{I}^{-}}^{T}$ on $\hm$, $\scrim$ respectively via
    \begin{align}\label{how solution attians past}
        \Psi|_{\hm}=\uppsi_{\hm},\qquad \lim_{u\longrightarrow-\infty}\int_{v_1}^{v_2}\int_{S^2}d\bar{v}\sin\theta d\theta d\phi\, |\partial_v\uppsi-\partial_v\uppsi_{\scrim}|^2=0.
    \end{align}
    The above defines a unitary Hilbert space isomorphism
    \begin{align}
        \mathscr{S}:\mathcal{E}_{\mathscr{H}^{-}}^{T}\oplus \mathcal{E}_{\mathscr{I}^{-}}^{T}\longrightarrow \mathcal{E}_{\mathscr{H}^{+}}^{T}\oplus \mathcal{E}_{\mathscr{I}^{+}}^{T}.
    \end{align}
\end{thm}
\begin{remark}
    Theorem \ref{physical space scattering mas20} above can be equally applied to either \eqref{RW} or \eqref{scalar RW} (under the restriction $\ell\geq2$), with the same spaces of radiation fields up to the obvious modification to the norms inside the integrals. We will use $\mathscr{S}$ to refer to the scattering theory of either \eqref{RW} or \eqref{scalar RW}.
\end{remark}
If we formally decompose $\psi$ solving \eqref{scalar RW} into its spherical harmonic components, and take the Fourier transform of the resulting equation, in the variable $t$, we get the radial $1$-dimensional Schr\"odinger equation
\begin{align}\label{ode}
    u''(\omega,\ell,r_*)+(\omega^2-V_{\ell}(r_*))u(\omega,\ell,r_*)=0,
\end{align}
where
\begin{align}
    V_{\ell}=\frac{\ell(\ell+1)\Omega^2}{r^2}-\frac{6M\Omega^2}{r^3}.
\end{align}
\begin{proposition}
    For any $\omega\neq0$, there exists a unique solution $\out(\omega,\ell,r_*)$ to \eqref{ode} satisfying
    \begin{align}\label{defining condition of Jost out}
        \lim_{r_*\longrightarrow\infty}e^{-i\omega r_*}\out=1,
    \end{align}
     and a unique solution $\hor(\omega,\ell,r_*)$ to \eqref{ode} satisfying 
     \begin{align}\label{defining condition of Jost hor}
        \lim_{r_*\longrightarrow-\infty}e^{i\omega r_*}\hor=1.
    \end{align}
\end{proposition}
\begin{proof}
    This is a standard result in scattering theory on the line for Schr\"odinger's equation, and was proven in the Schwarzschild context in \cite{BMB} for spin $0, \pm1, \pm2$.
\end{proof}
\begin{defin}
    Define 
    \begin{align}
        \horb(\omega,\ell,r_*):=\hor(-\omega,\ell,r_*),\qquad \outb(\omega,\ell,r_*)=\out(-\omega,\ell,r_*).
    \end{align}
\end{defin}
\begin{defin}
    The Wronskian of two functions $f,g$ of $r_*$ is defined by
    \begin{align}
        \mathfrak{W}(f,g):=fg'-f'g.
    \end{align}
\end{defin}
\begin{defin}\label{definition of reflection and transmission}
    Define the reflection coefficients $R(\omega,\ell),\tilde{R}(\omega,\ell)$ and the transmission coefficients $T(\omega,\ell),\tilde{T}(\omega,\ell)$ by
    \begin{align}\label{def:TR}
        \outb(\omega,\ell,r_*)=T(\omega,\ell)\hor(\omega,\ell,r_*)+R(\omega,\ell)\out(\omega,\ell,r_*),
    \end{align}
    \begin{align}\label{def:TR'}
        \horb(\omega,\ell,r_*)=\tilde{T}(\omega,\ell)\out(\omega,\ell,r_*)+\tilde{R}(\omega,\ell)\hor(\omega,\ell,r_*).
    \end{align}
\end{defin}
Note that we have
\begin{align}\label{relation Tt Rt to Wronskians}
\begin{split}
    \begin{pmatrix}
        \tilde{T}\\ \tilde{R}
    \end{pmatrix}
    &=\frac{1}{\mathfrak{W}(\out,\hor)}\begin{pmatrix}
        \mathfrak{W}(\horb,\hor)\\\mathfrak{W}(\out,\horb)
    \end{pmatrix}\\&
    =\frac{1}{\mathfrak{W}(\out,\hor)}
    \begin{pmatrix}
        -2i\omega\\\mathfrak{W}(\out,\horb)
    \end{pmatrix}.
\end{split}
\end{align}
Similarly, we have
\begin{align}\label{relation T R to Wronskians}
\begin{split}
    \begin{pmatrix}
        T\\R
    \end{pmatrix}
    &=\frac{1}{\mathfrak{W}(\hor,\out)}
    \begin{pmatrix}
        \mathfrak{W}(\outb,\out)\\\mathfrak{W}(\hor,\outb)
    \end{pmatrix}
    \\&=\frac{1}{\mathfrak{W}(\hor,\out)}
    \begin{pmatrix}
        2i\omega\\\mathfrak{W}(\hor,\outb)
    \end{pmatrix}.
\end{split}
\end{align}
In particular, we have
\begin{align}
    \tilde{T}=T.
\end{align}

\begin{defin}
    Assume that $\Psi$ is a finite energy solution to \eqref{RW} with induced radiation fields $\uppsi_{\mathscr{H}^{\pm}}$, $\uppsi_{\mathscr{I}^{\pm}}$ according to Theorem \ref{physical space scattering mas20}. Let $f_{i,\ell,m,\mathscr{H}^{\pm}}$ be the $(\ell,m)$ spherical harmonic component of $f_{i,\mathscr{H}^{\pm}}$, where $f_{i,\mathscr{H}^{\pm}}$ are such that $\uppsi_{\mathscr{H}^{\pm}}=-2\fancydstarring_2\fancydstarring_1(f_{1,\mathscr{H}^{\pm}},f_{2,\mathscr{H}^{\pm}})$, and define $f_{i,\ell,m,\mathscr{I}^{\pm}}$ analogously via $\uppsi_{\mathscr{I}^{\pm}}$. We define for $i=1,2$ and for almost every $\omega\neq0$
    \begin{align}
        -i\omega a_{i,\hp}(\omega,\ell,m)=\widehat{\partial_vf}_{i,\ell,m,\hp}(2{\omega}),\qquad -i\omega a_{i,\scrip}(\omega,\ell,m)=\widehat{\partial_uf}_{i,\ell,m,\scrip}(2{\omega}),
    \end{align}
    \begin{align}
        -i\omega a_{i,\hm}(\omega,\ell,m)=\widehat{\partial_uf}_{i,\ell,m,\hm}(2{\omega}),\qquad -i\omega a_{i,\scrim}(\omega,\ell,m)=\widehat{\partial_vf}_{i,\ell,m,\scrim}(2{\omega}).
    \end{align}
\end{defin}

In what follows, we suppress the indices $i, m$ and apply the scalar scattering relation to each $f_i$ separately. The following was proven in \cite{BMB}:
\begin{proposition}\label{scattering matrix relations among fixed frequency radiation fields}
    For a solution $\psi$ to \eqref{scalar RW} arising via $\mathscr{S}$ from scattering data $(\psi_{\hm},\psi_{\scrim})\in \mathcal{E}^T_{\hm}\oplus \mathcal{E}^T_{\scrim}$, the radiation fields $\psi_{\hp}$, $\psi_{\scrip}$ satisfy
    \begin{align}\label{relation microlocal hp to hm scrim}
         a_{\hp}=-\tilde{R} a_{\hm}+T a_{\scrim},
    \end{align}
    \begin{align}\label{relation microlocal scrip to hm scrim}
        a_{\scrip}=Ta_{\hm}-Ra_{\scrim}.
    \end{align}
    Similarly, for a solution $\psi$ to \eqref{scalar RW} arising via $\mathscr{S}^{-1}$ from scattering data $(\psi_{\hp},\psi_{\scrip})\in \mathcal{E}^T_{\hp}\oplus \mathcal{E}^T_{\scrip}$, the radiation fields $\psi_{\hm}$, $\psi_{\scrim}$ satisfy
    \begin{align}\label{relation microlocal hm to hp scrip}
      a_{\hm}=-\tilde{R}(-\omega)a_{\hp}+T(-\omega)a_{\scrip},
    \end{align}
    \begin{align}\label{relation microlocal scrim to hp scrip}
      a_{\scrim}={T}(-\omega)a_{\hp}-R(-\omega)a_{\scrip}.
    \end{align}
\end{proposition}
\subsection{The asymptotic behaviour of the reflection and transmission coefficients}

We recall the result of Visser in \cite{Visser} estimating $T$:
\begin{proposition}\label{BV theorem}
    Let $u$ satisfy $u''+(\omega^2-V)u=0$ for $\omega\in\mathbb{R}\setminus\{0\}$, $V$ real-valued and satisfying $V\in L^1(\mathbb{R})$. With $T$ defined as in \eqref{relation T R to Wronskians} and $\hor$, $\out$ denoting the respective Jost solutions, we have
    \begin{align}
        |T|^{-2}\leq \cosh^2\left[\int_{-\infty}^{\infty}dx\,\vartheta\right],
    \end{align}
    for $\vartheta$ defined by
    \begin{align}
        \vartheta=\frac{\sqrt{(h')^2+(\omega^2-V-h^2)^2}}{2h},
    \end{align}
    and $h$ is any $C^1$ positive function such that $h(+\infty)=h(-\infty)=|\omega|$.
\end{proposition}

For the low frequency behaviour of the transmission coefficient $T$ for each fixed $\ell$, we have the following result, using Proposition \ref{BV theorem}:
\begin{proposition}\label{BV prop}
    The transmission coefficient $T$ satisfies
    \begin{align}
        |T(\omega)|^{-1}\leq \left(2e\frac{(\ell+1)}{M|\omega|}\right)^{\ell+1}
    \end{align}
    for all $\ell\geq2$,  $\omega\in\mathbb{R}$ with $|\omega|\leq \frac{1}{4M}(\ell+1)$, $\omega\neq0$.
\end{proposition}
\begin{proof}
    We apply Proposition \ref{BV theorem} with  
    \begin{align}
        h:=\sqrt{\omega^2+V_{\ell}},
    \end{align}
    leading to
    \begin{align}
        \vartheta=\frac{\sqrt{(h')^2+4V_{\ell}^2}}{2h}.
    \end{align}
    Since $r^2V_{\ell}$ is increasing, we have
    \begin{align}
        h'=(2h)^{-1}V_{\ell}'\geq -\frac{\Omega^2 V_{\ell}}{rh}\geq -\frac{V_{\ell}}{\sqrt{\ell(\ell+1)}}.
    \end{align}
    Note that $2h\vartheta-h'={\sqrt{(h')^2+4V_{\ell}^2}}-h'$. The function on the right hand side is decreasing in $h'$, so we can estimate
    \begin{align}
        2h\vartheta-h'={\sqrt{(h')^2+4V_{\ell}^2}}-h'\leq \frac{V_{\ell}}{\sqrt{\ell(\ell+1)}}(\sqrt{1+4\ell(\ell+1)}+1)=\frac{2\sqrt{\ell+1}}{\sqrt{\ell}}V_{\ell}.
    \end{align}
    Thus
    \begin{align}\label{estimate}
        \int_{-\infty}^{\infty}dx \vartheta\leq \sqrt{\frac{\ell+1}{\ell}}\int_{-\infty}^{\infty}dx \frac{V_{\ell}}{\sqrt{V_{\ell}+\omega^2}}.
    \end{align}
    We estimate the integral on the right hand side in \eqref{estimate}. Change the integration variable to $r$, and let $r_0:=\frac{\ell+1}{|\omega|}$, and note
    \begin{align}
    \begin{split}
        \int_{-\infty}^{r_*(r_0)}dx \frac{V_{\ell}}{\sqrt{V_{\ell}+\omega^2}}&\leq \int_{-\infty}^{r_*(r_0)}dx \sqrt{V_{\ell}}\leq\sqrt{\ell(\ell+1)}\int_{2M}^{r_0}\frac{dr}{r\Omega}\\&=\sqrt{\ell(\ell+1)}\log\left(\frac{r_0}{M}-1+\sqrt{\left(\frac{r_0}{M}-1\right)^2-1}\right)\\&\leq \sqrt{\ell(\ell+1)}\log\frac{2r_0}{M}.
    \end{split}
    \end{align}
    For $r\geq r_0$, a straightforward estimate gives
    \begin{align}
        \begin{split}
            \int_{r_*(r_0)}^{\infty}dx \frac{V_{\ell}}{\sqrt{V_{\ell}+\omega^2}}\leq &\frac{1}{|\omega|}\int_{r_*(r_0)}^{\infty}dx V_{\ell}=\frac{1}{|\omega|}\left(\frac{\ell(\ell+1)}{r_0}-\frac{3M}{r_0^2}\right)\leq \ell.
        \end{split}
    \end{align}
    Therefore, 
    \begin{align}
        \begin{split}
            \int_{-\infty}^{\infty}dx \vartheta\leq (\ell+1)\log\frac{2er_0}{M}.
        \end{split}
    \end{align}
    By \cite{Visser}, we have
    \begin{align}
        |T|^{-1}\leq \left(\frac{2er_0}{M}\right)^{\ell+1}=\left(\frac{2e(\ell+1)}{M|\omega|}\right)^{\ell+1}.
    \end{align}
\end{proof}
For $|\omega|\geq \frac{1}{4M}(\ell+1)$, we can bound $T$ away from 0 using the estimates derived in \cite{Boonserm}:
\begin{proposition}\label{boonserm prop}
The transmission coefficient $T$ satisfies
    \begin{align}
        |T|^2\;> \frac{1}{2}
    \end{align}
    for all $\ell\geq2$,  $\omega\in\mathbb{R}$ with $|\omega|\geq \frac{1}{4M}(\ell+1)$, $\omega\neq0$.
\end{proposition}
\begin{proof}
    Equation (24) of \cite{Boonserm} gives
    \begin{align}
    \begin{split}
        |T|^2&\geq \frac{108M^2\omega^2[27M^2\omega^2-\ell(\ell+1)]}
    {[54M^2\omega^2-\ell(\ell+1)]^2}=\frac{[54M^2\omega^2-\ell(\ell+1)]^2-\ell^2(\ell+1)^2}
    {[54M^2\omega^2-\ell(\ell+1)]^2} \\&=1-\left(\frac{\ell(\ell+1)}
    {54M^2\omega^2-\ell(\ell+1)}\right)^2\\&\geq 1-\left(\frac{1}{54/16-1}\right)^2>\frac{1}{2}.
    \end{split}
    \end{align}
\end{proof}

\section{Redshift estimates for the Regge--Wheeler equation in forwards evolution}

We recall the standard redshift estimates near $\hp$ as they apply to the Regge--Wheeler equation following \cite{DHR16}. We have:

\begin{proposition}\label{prop: the thing that nobody noticed apparently}
    Assume that $\psi$ solves \eqref{scalar RW} in the region
    \begin{align}
        \mathcal{N}=\{(u,v)\times S^2; (u,v)\in [u_0,\infty)\times [v_0,v_1]\},
    \end{align}
    and is supported on $\ell\geq2$, such that for $v=v_0$ we have
    \begin{align}\label{odd regularity assumption}
        \int_{\underline{\mathscr{C}}_{v_0}\cap \mathcal{N}}dud\mathrm{Vol}_{S^2}\;\Omega^{-2}(\partial_u\psi)^2+\Omega^2|\sln\psi|^2+\frac{\Omega^2}{r^2}|\psi|^2<\infty,
    \end{align}
    and for any $v\geq v_0$,
    \begin{align}\label{odd degenerate regularity assumption}
        \int_{v_0}^{v}\int_{S^2}dv\,d\mathrm{Vol}_{S^2}\, |\partial_v \psi|_{u=u_0}|^2+{\Omega^2}|{\slashed{\nabla}}\psi|_{u=u_0}|^2+\frac{\Omega^2}{r^3}|\psi|_{u=u_0}|^2<\infty.
    \end{align}
    Then we have
    \begin{align}
        \int_{\underline{\mathscr{C}}_{v}\cap\mathcal{N}}dud\mathrm{Vol}_{S^2} {\Omega^{-2}}(\partial_u\psi)^2\lesssim\text{left hand side of }\eqref{odd regularity assumption}+\text{left hand side of }\eqref{odd degenerate regularity assumption}.
    \end{align}
\end{proposition}
\begin{proof}
    See Proposition 11.3.1 of \cite{DHR16}.
\end{proof}
Higher $\partial_U$ regularity at $\hp$ requires commuting the radiation fields by $\lapo$, and we have
\begin{proposition}\label{the thing that nobody noticed commuted}
    Assume that $\psi$ solves \eqref{scalar RW} in the region
    \begin{align}
        \mathcal{N}=\{(u,v)\times S^2; (u,v)\in [u_0,\infty)\times [v_0,v_1]\},
    \end{align}
    and is supported on $\ell\geq2$, such that for $v=v_0$ we have
    \begin{align}\label{odd regularity assumption n}
    \begin{split}
        \sum_{i+j+k\leq n}
        \int_{\underline{\mathscr{C}}_{v_0}\cap\mathcal{N}}
        du\,d\mathrm{Vol}_{S^2}\;\Bigg[
        &\Omega^{-2}\left|\partial_u
        (\Omega^{-2}\partial_u)^i
        (\slno)^{j}\partial_t^k\psi\right|^2\\
        &+\frac{\Omega^2}{r^2}\left|
        (\Omega^{-2}\partial_u)^i
        (\slno)^{j+1}\partial_t^k\psi\right|^2\\
        &+\frac{\Omega^2}{r^2}\left|
        (\Omega^{-2}\partial_u)^i
        (\slno)^{j}\partial_t^k\psi\right|^2
        \Bigg]<\infty,
    \end{split}
    \end{align}
    and
    \begin{align}\label{odd degenerate regularity assumption n}
    \begin{split}
        \sum_{i+j+k\leq n}
        \int_{\mathscr{C}_{u_0}\cap\mathcal{N}}
        dv\,d\mathrm{Vol}_{S^2}\;\Bigg[
        &\left|\partial_v^{i+1}
        (\slno)^{j}\partial_t^k\psi\right|^2\\
        &+\frac{\Omega^2}{r^2}\left|
        (\partial_v)^i
        (\slno)^{j+1}\partial_t^k\psi\right|^2\\
        &+\frac{\Omega^2}{r^3}\left|
        \partial_v^i
        (\slno)^{j}\partial_t^k\psi\right|^2
        \Bigg]<\infty.
    \end{split}
    \end{align}
    Then for any $v\geq v_0$, we have
    \begin{align}
        \sum_{k=0}^{n}\int_{\underline{\mathscr{C}}_{v}\cap\mathcal{N}}du d\mathrm{Vol}_{S^2}\frac{1}{\Omega^2}\left(\partial_u\left(\frac{1}{\Omega^2}\partial_u\right)^k\psi\right)^2&\lesssim\text{left hand side of }\eqref{odd regularity assumption n}+\text{left hand side of }\eqref{odd degenerate regularity assumption n}.
    \end{align}
\end{proposition}
\begin{proof}
    See the redshift estimates of \cite[\S\S~11.3 and~11.5]{DHR16}.
\end{proof}
\section{Proofs of main theorems}
We first study the scattering construction of the gauge invariant components in isolation of the remainder of the system. When we subsequently turn to the full linearised system, we will prove results showing that polynomial decay along $\hp$ induces polynomial decay along $\scrip$, allowing us to construct asymptotically flat solutions to the linearised system \fullsystem. 
\subsection{Backwards scattering for the gauge invariant components}
\subsubsection{Backwards scattering for the Regge--Wheeler equation}
\begin{proof}[Proof of Theorem \ref{RW thm}]
    Let $\uppsi_{\hp}=\fancyt(f_1,f_2)$ with $f_i\in \RWspace$. Then we immediately have that $\omega RT^{-1}|_{\omega/2}\hat{f_i}\in L^2(\mathbb{R})$ by Propositions \ref{BV prop}, \ref{boonserm prop}. Let ${\partial_u g_{i,\ell m}}$ be the inverse Fourier transform of $i\omega R T^{-1}|_{\omega/2} \hat{f}_{i,\ell m}$, and let $\uppsi_{\scrip}$ be such that 
    \begin{align}
        \uppsi_{\scrip}=\fancyt\left(g_1,g_2\right).
    \end{align}
    By Propositions \ref{BV prop} and \ref{boonserm prop}, we have that $\uppsi_{\hp}\in \mathcal{E}^T_{\hp}$, $\partial_u\uppsi_{\scrip}\in L^2(\scrip)$. Then by Theorem \ref{physical space scattering mas20}, there exists a unique solution $\Psi$ to \eqref{RW} attaining $\uppsi_{\hp}$, $\uppsi_{\scrip}$ in the sense of \eqref{how solution attians future}. Note that $\Psi=0$ for $v\leq0$. This is easily seen by noting that the vanishing of $\partial_v\uppsi_{\hp}$ for $v\leq0$, and the vanishing of $\partial_u\uppsi_{\hm}$ by Proposition \ref{scattering matrix relations among fixed frequency radiation fields}, imply by uniqueness in the sideways characteristic problem that $\nabla_{\partial_t}\Psi=0$, which implies that $\Psi$ is stationary and has finite energy on the surface $\{v=-1\}$, which then gives that $\Psi=0$ for $v\leq0$. Extendibility to $U>0$ follows from Proposition \ref{prop: the thing that nobody noticed apparently}.
\end{proof}

\subsubsection{Backwards scattering for the Teukolsky equations}

\begin{proof}[Proof of Theorem \ref{plus two thm}] 
We take (noting \eqref{momentum condition on +2})
\begin{align}
\begin{split}
    F_{\mathscr{H}^+}&=2M\int_0^v e^{\frac{1}{2M}(v-\bar{v})} \upalpha_{\mathscr{H}^+}d\bar{v}\\&=-2M\int_v^{\infty} e^{\frac{1}{2M}(v-\bar{v})} \upalpha_{\mathscr{H}^+}d\bar{v}.
\end{split}
\end{align}
Young's convolution inequality and the fact that $\upalpha_{\hp}\in \plustwospace$ imply that $F_{\hp}\in L^2(\hp)$. Let $h_i$, $f_i$ be scalar functions supported on $\ell\geq 2$ such that $F=-2\fancydstarring_2\fancydstarring_1(h_1,h_2)$, $\upalpha_{\hp}=-2\fancydstarring_2\fancydstarring_1(f_1,f_2)$. Since $\frac{1}{2M}F_{\hp}-\partial_v F_{\hp}=-2M\upalpha_{\hp}$, we immediately have
\begin{align}
    \hat{h}_{i,\ell m}=-\frac{2M\hat{f}_{i, \ell m}}{\frac{1}{2M}+i\omega}.
\end{align}
Our assumptions on $\upalpha_{\hp}$ then imply
\begin{align}
    \sum_{\ell=2}^{\infty}\sum_{m=-\ell}^{\ell} \int_{-\infty}^{\infty}d\omega \, \Lambda W(\omega,\ell)(\Lambda^2+36M^2\omega^2)|\hat{h}_{i,\ell m}|^2<\infty.
\end{align}
In particular, we have that $\mathcal{A}_2F_{\hp}$, $\mathcal{A}_2^2F_{\hp}$, $\partial_v F_{\hp}$, $\int_{0}^{v}d\bar{v} \mathcal{A}_2^i F_{\hp}$ for $i=0,1,2$ are all in $L^2(\hp)$. Define
\begin{align}
    \uppsi_{\hp}:=\int^{v}_0d\bar{v}\left[\mathcal{A}_2(\mathcal{A}_2-2)F_{\mathscr{H}^+}-6M\partial_v F_{\mathscr{H}^+}\right].
\end{align}
For $g_1, g_2$ scalar functions supported on $\ell\geq2$ such that $\uppsi_{\hp}=-2\fancydstarring_2\fancydstarring_1(g_1,g_2)$, we have
\begin{align}
    -i\omega \hat{g}_{i,\ell m}=(\Lambda+6Mi\omega)\hat{h}_{i,\ell m}.
\end{align}
Thus
\begin{align}
    \|g_i\|_{\RWspace}^2
    =\|f_i\|_{\plustwospace}^2,
\end{align}
and we see that $\uppsi_{\hp}\in\RWspace$.
    We now follow the argument leading to Theorem \ref{RW thm} to construct $\Psi$ attaining $\uppsi_{\hp}$ as its radiation field at $\hp$. We then integrate the second equation of \eqref{hier} with data from $\upalpha_{\hp}$ and
    \begin{align}
        \Omega{\psi}|_{\mathscr{H}^+}&=\frac{1}{(2M)^3}(\mathcal{A}_2-3)F_{\mathscr{H}^+}.
    \end{align}
    We then have that $\alpha$ satisfies \eqref{T+2} following the argument of Proposition 8.1.1 of \cite{Mas20}.
    The extendibility of $\Omega^{-2}\partial_u\Omega^2\alpha$ to $U>0$ in $L^2_{loc}$ follows immediately by \eqref{hier} and energy conservation for $\eqref{RW}$.
\end{proof}

In what follows, we will apply the Teukolsky--Starobinsky identities to the radiation fields along $\hp$, $\hm$. Along $\hp$, we may write \eqref{eq:228} as 
\begin{align}\label{TS on hp}
    (2M\partial_v-1)2M\partial_v (2M\partial_v+1) (2M\partial_v+2)\ablins_{\hp}=\left[2\fourthorder-6M\partial_v\right]\alins_{\hp}.
\end{align}
Similarly, along $\hm$ we write
\begin{align}\label{TS on hm}
    (2M\partial_u-1)2M\partial_u (2M\partial_u+1) (2M\partial_u-2)\alins_{\hm}=\left[2\fourthorder+6M\partial_u\right]\ablins_{\hm}.
\end{align}

\begin{proof}[Proof of Theorem \ref{minus two thm}]
    We take
    \begin{align}
    \begin{split}
        \underline{\uppsi}_{\hp}&=(2M)^3(2M\partial_v+1)(2M\partial_v+2)\underline{\upalpha}_{\hp}
        \\&=2(2M)^3\underline\upalpha_{\mathscr{H}^+}+3(2M)^4\partial_v \underline\upalpha_{\mathscr{H}^+}+(2M)^5\partial_v^2\underline\upalpha_{\mathscr{H}^+}.
    \end{split}
    \end{align}
    The assumptions of Theorem \ref{minus two thm} immediately imply that $\underline{\uppsi}_{\hp}\in\RWspace$. Moreover, it is clear that $\underline{\uppsi}_{\hp}=0$ for $v\leq0$. Thus Theorem \ref{RW thm} applies, giving us $\underline{\Psi}$ which attains $\underline{\uppsi}_{\hp}$ as its radiation field at $\hp$, and we note already that $\underline{\Psi}=0$ for $v\leq0$. We now integrate \eqref{hier'} with data $\underline{\alpha}|_{v=-1}=\underline{\psi}|_{v=-1}=0$, since the assumption that $\underline{\upalpha}_{\hp}=0$ for $v\leq0$ and that the trace of $\Omega^2\underline{\alpha}$ vanishes on $\hm$ implies that $\underline{\alpha}=0$ for $v\leq0$ by the uniqueness property of the sideways characteristic problem for \eqref{T-2}. It is immediate that the trace of $\Omega^{-2}\underline{\alpha}$ on $\hp$ is $\underline{\upalpha}_{\hp}$ by restricting \eqref{hier'} to $\hp$ and appealing to uniqueness for ordinary differential equations. To show that \eqref{T-2} is satisfied, we note that
    \begin{align}\label{transprt the eqn -2}
        \left(\frac{r^2}{\Omega^2}\nablav\right)^2\mathcal{T}^{-2}r\Omega^2\underline{\alpha}=0,
    \end{align}
    where $\mathcal{T}^{-2}r\Omega^2\underline{\alpha}$ is the difference of the left and right hand sides of \eqref{T-2}. We use the fact that $\underline{\alpha}=0$ identically in $v\leq0$ to integrate \eqref{transprt the eqn -2} and show \eqref{T-2}. The extendibility of $\Omega^{-2}\underline{\alpha}$ in $H^1_{loc}$ to $U>0$ follows from Theorem \ref{RW thm} above and from Propositions 12.1.2, 12.2.1--12.2.7, and Corollary 12.3 of \cite{DHR16}.
\end{proof}
\subsection{Backwards scattering for the linearised Einstein equations}
\subsubsection{Estimates on the derivatives of the scattering matrix elements for Regge--Wheeler}
In order to obtain polynomial decay along $\scrip$ for solutions to \eqref{RW} obtained via Theorem \ref{RW thm}, we must control the derivatives of $R/T$ with quantitative estimates in both $\omega$ and $\ell$. This is the subject of the current section.
\begin{proposition}\label{exotic potential prop}
    There exists $c>0$ such that, for $\omega\in\mathbb{R}\setminus\{0\}$ and for any fixed $x\in\mathbb{R}$, we have that $V_{\ell,\zeta}$ defined by
    \begin{align}
        V_{\ell,\zeta}:=\frac{\omega^2}{\zeta^2}V_{\ell}\left(\frac{\omega x}{\zeta}\right)
    \end{align}
    is holomorphic for $\zeta\in\mathbb{C}$ in a neighbourhood of $D_{\omega,\ell}$, where
    \begin{align}
        D_{\omega,\ell}:=\left\{\zeta:|\omega-\zeta|\leq \frac{c|\omega|}{\ell+1}\right\}. 
    \end{align}
    Moreover, $V_{\ell,\zeta}$ satisfies 
    \begin{align}
        \sup_{\zeta\in D_{\omega,\ell}}|V_{\ell,\zeta}(x)|
        \lesssim G_{\ell}(x),
    \end{align}
    where
    \begin{align}
        G_{\ell}(x)= \ell(\ell+1)
        \begin{cases}
            e^{x/(4M)},& x\leq0,\\
            (1+x)^{-2},&x\geq0.
        \end{cases}
    \end{align}
\end{proposition}
\begin{proof}
    By Propositions IV.2 and IV.3 of \cite{BMB}, in particular (IV.24)--(IV.25), and the real analyticity of $r$ as a function of $r_*$, the result follows upon noting that, for $c>0$ sufficiently small, we have that
    \begin{align}
        \Re\left(\frac{\omega}{\zeta}\right)>\frac{1}{2},\qquad \left|\frac{\omega}{\zeta}\right|<2
    \end{align}
    uniformly in $\zeta\in D_{\omega,\ell}$.
\end{proof}
With Proposition \ref{exotic potential prop}, we can immediately establish 
\begin{proposition}
    For $\omega\in\mathbb{R}\setminus\{0\}$ and $\zeta\in D_{\omega,\ell}$, let $u^{(-\infty)}$ be the Jost solution to the equation
    \begin{align}\label{exotic equation}
        \frac{d^2}{dx^2}u+(\omega^2-V_{\ell,\zeta})u=0
    \end{align}
    satisfying $ \lim_{x\longrightarrow-\infty}e^{i\omega x}u^{(-\infty)}=1$. For any fixed $x\in\mathbb{R}$, we have that $u^{(-\infty)}$ is holomorphic in $\zeta$ in a neighbourhood of $D_{\omega,\ell}$.
\end{proposition}
\begin{proof}
    Following the argument of Proposition IV.1 of \cite{BMB}, we consider the Volterra equation 
    \begin{align}
        u^{(-\infty)}(\zeta,x)=e^{-i\omega x}+\int_{-\infty}^{x}dy \frac{\sin(\omega(x-y))}{\omega}V_{\ell,\zeta}(y)u^{(-\infty)}(y).
    \end{align}
    By Proposition \ref{exotic potential prop}, each term in the Neumann series for $u^{(-\infty)}$ is holomorphic in $\zeta$ for $\zeta\in D_{\omega,\ell}$, and is bounded by
    \begin{align}
        \frac{1}{n!}\left(\frac{1}{|\omega|}\int_{-\infty}^{\infty}dy|V_{\ell,\zeta}(y)|\right)^n.
    \end{align}
    Taking $c$ smaller if necessary, Proposition \ref{exotic potential prop} ensures locally uniform convergence of the Neumann series for $u^{(-\infty)}$ for $\zeta$ in a neighbourhood of $D_{\omega,\ell}$, which implies the result.
\end{proof}
\begin{proposition}\label{estimates on R/T prop}
    $R$ and $T$ satisfy
    \begin{align}
        \left|\partial_\omega^{k}\left(\frac{R(\omega,\ell)}{T(\omega,\ell)}\right)\right|\lesssim C(k)\left(\frac{\ell+1}{|\omega|}\right)^{k}\sqrt{W(2\omega,\ell)}
    \end{align}
\end{proposition}
\begin{proof}
    Define $A(\zeta)$, $B(\zeta)$ by
    \begin{align}
        \begin{split}
            A(\zeta)=1-\frac{1}{2i\omega}\int_{-\infty}^{\infty}dy\, e^{i\omega y}V_{\ell,\zeta}(y)u^{(-\infty)}(y),\qquad B(\zeta)=\frac{1}{2i\omega}\int_{-\infty}^{\infty}dy\, e^{-i\omega y}V_{\ell,\zeta}(y)u^{(-\infty)}(y).
        \end{split}
    \end{align}
    Note that for $\zeta\in\mathbb{R}\cap D_{\omega,\ell}$, we have $B(\zeta,\ell)=-R(\zeta,\ell)/T(\zeta,\ell)$ (see equations (3.35, 3.36) of \cite{mas26}). We have established in Proposition \ref{exotic potential prop} that $V_{\ell,\zeta}$ are majorised by $G_{\ell}(x)$ uniformly in $\zeta$. This implies that $u^{(-\infty)}$ is bounded by $e^{\frac{1}{|\omega|}\int_{-\infty}^{\infty}|G_{\ell}(z)|}$. For fixed $\omega, \ell$, Cauchy's estimate then implies
    \begin{align}
        |\partial_\zeta (V_{\ell,\zeta} u^{(-\infty)})|\lesssim G_{\ell}(y)
    \end{align}
    locally uniformly in $\zeta$. Therefore, $B$ is holomorphic in a neighbourhood of $D_{\omega,\ell}$ by Lebesgue's dominated convergence theorem. It therefore suffices to establish
    \begin{align}
        \sup_{\zeta\in D_{\omega,\ell}}|B(\zeta)|\lesssim \sqrt{W(2\omega,\ell)},
    \end{align}
    where the constant above is uniform in $\omega,\ell$. 
    For a solution $u$ to \eqref{exotic equation}, consider
    \begin{align}
        J^{\pm}(x):=|u'(x)|^2+(\omega^2\pm V_{\ell}(x))|u(x)|^2.
    \end{align}
    We compute
    \begin{align}
        J^+{}'=V_{\ell}'|u|^2+4V_{\ell}\Re(u\overline{u}')+2\Re((V_{\ell,\zeta}-V_{\ell})u\overline{u}').
    \end{align}
    Let $h=\sqrt{\omega^2+V_{\ell}}$. Then we have $V_{\ell}'=2h'h$, and
    \begin{align}
            V_{\ell}'|u|^2=\frac{h'}{h}J^++\frac{h'}{h}\left(h^2|u|^2-|u'|^2\right).
    \end{align}
    We also write
    \begin{align}
    \begin{split}
        J^+{}'&=\frac{h'}{h}(2h^2|u|^2)+4V_{\ell}\Re(u\overline{u}')+2\Re((V_{\ell,\zeta}-V_{\ell})u\overline{u}')\\&=\frac{h'}{h}J^++\frac{h'}{h}(h^2|u|^2-|u'|^2)+4V_{\ell}\Re(u\overline{u}')+2\Re((V_{\ell,\zeta}-V_{\ell})u\overline{u}').
    \end{split}
    \end{align}
    Take 
    \begin{align}
        \vartheta=\frac{\sqrt{(h')^2+4V_{\ell}^2}}{2h}.
    \end{align}
    Then Cauchy--Schwarz gives
    \begin{align}
    \begin{split}
        \frac{h'}{h}(h^2|u|^2-|u'|^2)
        +4V_\ell\Re(u\overline{u'})&\leq\frac1h\sqrt{(h')^2+4V_\ell^2}
        \sqrt{(h^2|u|^2-|u'|^2)^2+4h^2|u|^2|u'|^2}.
    \end{split}
    \end{align} 
    We then use $(h^2|u|^2-|u'|^2)^2+4h^2|u|^2|u'|^2=(h^2|u|^2+|u'|^2)^2$ to get
    \begin{align}
        \frac{h'}{h}(h^2|u|^2-|u'|^2)
        +4V_\ell\Re(u\overline{u'})\leq 2\vartheta J^+.
    \end{align}
    Therefore,
    \begin{align}
        J^+{}'&\leq\frac{h'}{h}J^++2\vartheta J^++2\Re((V_{\ell,\zeta}-V_\ell)u\overline{u}').
    \end{align}
    We further estimate
    \begin{align}\label{what}
    \begin{split}
        2\Re((V_{\ell,\zeta}-V_{\ell})u\overline{u}')&\leq 2|V_{\ell,\zeta}-V_{\ell}||u||u'|\leq \frac{|V_{\ell,\zeta}-V_{\ell}|}{h}(h^2|u|^2+|u'|^2)=\frac{|V_{\ell,\zeta}-V_{\ell}|}{h}J^+.
    \end{split}
    \end{align}
    We have shown
    \begin{align}
        J^+{}'\leq \left(\frac{h'}{h}+2\vartheta+\frac{|V_{\ell,\zeta}-V_{\ell}|}{h}\right)J^+.
    \end{align}
    Since $h(+\infty)=h(-\infty)$, we have $\int \frac{h'}{h}=0$. In the region of the $(\omega,\ell)$ parameter space where $|\omega|\leq \frac{1}{4M}(\ell+1)$, the proof of Proposition \ref{BV prop} gives
    \begin{align}
        2\int_{\mathbb{R}}\vartheta\leq \log {W}(2\omega,\ell).
    \end{align}
    Thus we have by Gr\"onwall's inequality
    \begin{align}
        J^+(+\infty)\leq J^+(-\infty) W(2\omega,\ell)\exp\left[\int_{\mathbb{R}}\frac{|V_{\ell,\zeta}-V_{\ell}|}{h}\right].
    \end{align}
    Let $a=\omega/\zeta$. Then $|a-1|\lesssim c/(\ell+1)$. We estimate
    \begin{align}
        V_{\ell,\zeta}(x)-V_{\ell}(x)=a^2V_{\ell}(ax)-V_{\ell}(x)=\int_1^a db \, 2bV_{\ell}(bx)+b^2xV_{\ell}'(bx).
    \end{align}
    For $x$ sufficiently large and positive, we have, by (IV.10)
    of \cite{BMB} and the identity $r'(z)=1-2M/r(z)$, uniformly
    for $z=bx$ with $b$ on the straight line segment joining
    $1$ to $a$,
    \begin{align}
        V_{\ell}(z)=\frac{\ell(\ell+1)}{z^2}+O\left(\ell^2\frac{\log x}{x^3}\right),\qquad V_{\ell}'(z)=-\frac{2\ell(\ell+1)}{z^3}+O\left(\ell^2\frac{\log x}{x^4}\right).
    \end{align}
    We immediately find
    \begin{align}
        \begin{split}
            |a^2V_{\ell}(ax)-V_{\ell}(x)|\lesssim |a-1|\ell^2 \frac{\log x}{x^3}\lesssim \ell\frac{\log x}{x^3}.
        \end{split}
    \end{align}
    Thus
    \begin{align}
        \begin{split}
            \frac{|V_{\ell,\zeta}-V_{\ell}|}{h}\leq \frac{|V_{\ell,\zeta}-V_{\ell}|}{\sqrt{V_{\ell}}}\lesssim \frac{\log x}{x^2}.
        \end{split}
    \end{align}
    For $x$ large and negative, we follow an analogous route using that $|r(z)-2M|\sim e^{\frac{\Re z}{2M}}$, thus $|V_{\ell}(z)|+|V'_{\ell}(z)|\lesssim \ell^2 e^{\frac{\Re z}{2M}}$, and we find (taking $c$ smaller if necessary),
    \begin{align}
        \frac{|V_{\ell,\zeta}-V_{\ell}|}{h}\leq\frac{|V_{\ell,\zeta}-V_{\ell}|}{\sqrt{V_{\ell}}}\lesssim (1+|x|)e^{\frac{x}{8M}}.
    \end{align}
    It is straightforward to apply the above arguments to show that for any compact region in $x$ we have $\frac{|V_{\ell,\zeta}-V_{\ell}|}{\sqrt{V_{\ell}}}\lesssim 1$. We now find 
    \begin{align}
        J^+(-\infty)=2\omega^2.
    \end{align}
    Using the asymptotic behaviour of $u^{(-\infty)}$ as $x\longrightarrow+\infty$, we have
    \begin{align}
        J^+(+\infty)=2\omega^2(|A|^2+|B|^2).
    \end{align}
    We have established the proposition in the range $|\omega|\leq \frac{1}{4M}(\ell+1)$. To extend the result beyond, we use $J^-$, noting that for $|\omega|\geq \frac{1}{4M}(\ell+1)$, we have $\omega^2-V_{\ell}\geq \frac{11}{27}\omega^2$ since $V_{\ell}\leq \ell(\ell+1)/27M^2$. Starting from
    \begin{align}
        J^-{}'=-V_{\ell}'|u|^2+2\Re((V_{\ell,\zeta}-V_{\ell})u\overline{u}'),
    \end{align}
    we obtain
    \begin{align}
        -V_{\ell}'|u|^2\leq \frac{27}{11}\frac{|V_{\ell}'|}{\omega^2}J^-.
    \end{align}
    As with \eqref{what}, we have
    \begin{align}
       2\Re\left((V_{\ell,\zeta}-V_\ell)u\overline{u'}\right)\lesssim \frac{|V_{\ell,\zeta}-V_\ell|}{\sqrt{V_\ell}}J^-.
    \end{align}
    We then have
    \begin{align}
        (J^-)'\lesssim\left(\frac{|V_\ell'|}{\omega^2}+\frac{|V_{\ell,\zeta}-V_\ell|}{\sqrt{V_{\ell}}}\right)J^-.
    \end{align}
    The first term is bounded by $\int_{\mathbb{R}}|\omega|^{-2}|V_{\ell}'|\lesssim 1$. The second term can be bounded as with $J^+$. Gr\"onwall's inequality now gives
    \begin{align}
        J^-(+\infty)\lesssim J^-(-\infty),
    \end{align}
    which immediately implies 
    \begin{align}
        |B|\lesssim 1
    \end{align}
    for $|\omega|\geq \frac{1}{2M}(\ell+1)$.
\end{proof}
\subsubsection{Transporting polynomial decay from $\hp$ to $\scrip$ for the Regge--Wheeler equation}
We are now ready to show
\begin{corollary}
    Assume $\Psi$ arises via Theorem \ref{RW thm} from ${\uppsi}_{\hp}$ such that ${\uppsi}_{\hp}, v{\uppsi}_{\hp}\in\RWspace$. Then the radiation field of $\Psi$ at $\scrip$ satisfies
    \begin{align}
        \int_{\scrip} dud\mathrm{Vol}_{S^2}\, u^2|\partial_u\uppsi_{\scrip}|^2\lesssim \|\uppsi_{\hp}\|^2_{\RWspace}+\|v\uppsi_{\hp}\|^2_{\RWspace}.
    \end{align}
\end{corollary}
\begin{proof}
    Let $f_i$, $g_i$, $i=1,2$ be scalar functions supported on $\ell\geq2$ such that $\uppsi_{\hp}=-2\fancydstarring_2\fancydstarring_1(f_1,f_2)$, $\uppsi_{\scrip}=-2\fancydstarring_2\fancydstarring_1(g_1,g_2)$. Then we have that $\widehat{\partial_u g_{i,\ell m}}=i\omega \frac{R}{T}\big|_{\omega/2}\hat{f}_{i,\ell m}$. Proposition \ref{estimates on R/T prop} then implies
    \begin{align}
        \left|\partial_\omega \widehat{\partial_u g_{i,\ell m}}\right|^2\lesssim (\ell+1)^2W(\omega,\ell)|\hat{f}|^2+\omega^2W(\omega,\ell)|\partial_\omega \hat{f}|^2.
    \end{align}
    Let $I_{\ell}=\left(-\frac{\ell+1}{2M},\frac{\ell+1}{2M}\right)$. Since our assumptions imply that $\hat{f}_{i, \ell m}\in H^1(\mathbb{R})$ and $\hat{f}(0)=0$, a Hardy inequality gives
    \begin{align}
        \int_{I_{\ell}} d\omega\, W |\hat{f}|^2\leq \frac{4}{(2\ell+1)^2}\int_{I_{\ell}} d\omega \,\omega^2W |\partial_\omega \hat{f}|^2.
    \end{align}
    Therefore, we have
    \begin{align}
        \int_{\mathbb{R}} d\omega\,   \left|\partial_\omega \widehat{\partial_u g_{i,\ell m}}\right|^2\lesssim \int_{\mathbb{R}} d\omega \,\omega^2W \left[|\hat{f}|^2+|\partial_\omega \hat{f}|^2\right].
    \end{align}
    Note also that Hardy's inequality implies $\omega^{-1}\widehat{\partial_u g_{i, \ell m}}\in L^2(I_{\ell})$, we have $\lim_{\omega\longrightarrow0}\widehat{\partial_u g_{i, \ell m}}=0$. Thus $\widehat{\partial_u g_{i, \ell m}}\in H^1(\mathbb{R})$. Applying Plancherel, multiplying by \(\Lambda\) and summing over angular frequencies gives the result.
\end{proof}
Iterating the above argument with $v^j\Psi\in\RWspace$ yields
\begin{corollary}\label{iterated polynomial decay corollary}
    For $k\geq1$, assume $\Psi$ arises via Theorem \ref{RW thm} from ${\uppsi}_{\hp}$ such that $v^j{\uppsi}_{\hp}\in\RWspace$, $j=0,\dots,k$. Then the radiation field of $\Psi$ at $\scrip$ satisfies
    \begin{align}
        \int_{\scrip} dud\mathrm{Vol}_{S^2}\, u^{2k}|\partial_u\uppsi_{\scrip}|^2\lesssim C(k) \sum_{j=0}^{k}\|v^j\uppsi_{\hp}\|^2_{\RWspace}.
    \end{align}
\end{corollary}
\subsubsection{Estimating \texorpdfstring{$\protect\alin$}{alpha} curvature near future null infinity}
\begin{proposition}\label{estimate on alin near scrip prop}
    Assume $\alpha$ arises from $\upalpha_{\hp}\in\plustwospace$ via Theorem \ref{plus two thm}. If $\upalpha_{\hp}\in\plustwospace$ is such that $v^{j}F_{\hp}\in\mathcal{E}_{\hp}$ for $j=0,1,2$, where $F_{\hp}=2M\int_0^{v}d\bar{v} e^{\frac{v-\overline{v}}{2M}}\upalpha_{\hp}$, then for any fixed $u_0\in\mathbb{R}$, we have
    \begin{align}
        \begin{split}
            \int_{\mathscr{C}_{u_0}} r^4|\alpha|^2\lesssim \sum_{j=0}^2 \|v^j F_{\hp}\|^2_{\mathcal{E}_{\hp}}.
        \end{split}
    \end{align}
\end{proposition}
\begin{proof}
    Define $\uppsi_{\hp}:=\int^{v}_0d\bar{v}\left[\mathcal{A}_2(\mathcal{A}_2-2)F_{\mathscr{H}^+}-6M\partial_v F_{\mathscr{H}^+}\right].$
    Let $h_i$, $f_i$, $i=1,2$ be scalar functions supported on $\ell\geq2$ such that $\uppsi_{\hp}=-2\fancydstarring_2\fancydstarring_1(f_1,f_2)$, $F_{\hp}=-2\fancydstarring_2\fancydstarring_1(h_1,h_2)$. Suppressing angular indices, we have
    \begin{align}
        -i\omega \hat{f}=(\Lambda+6Mi\omega)\hat{h}.
    \end{align}
    Differentiating in $\omega$ for $j=0,1,2$ gives
    \begin{align}
        \begin{split}
            |\omega \partial_\omega^j \hat{f}|\lesssim \Lambda \sum_{i=0}^j\frac{|\partial_\omega^i \hat{h}|}{|\omega|^{j-i}}+6M|\omega \partial_\omega^j\hat{h}|.
        \end{split}
    \end{align}
    For $I_{\ell}=\left(-\frac{1}{2M}(\ell+1),\frac{1}{2M}(\ell+1)\right)$, Hardy's inequality gives, using that $\hat{h}(0)=\partial_\omega \hat{h}(0)=0$,
    \begin{align}
        \int_{I_{\ell}}d\omega\,W\frac{|\partial_\omega^i\hat{h}|^2}{|\omega|^{2(j-i)}}\lesssim \int_{I_{\ell}}d\omega\, W|\partial_\omega^j \hat{h}|^2.
    \end{align}
    We deduce for $j=0,1,2$ that
    \begin{align}
        \sum_{j=0}^2\|v^j\uppsi_{\hp}\|_{\RWspace}^2\lesssim \sum_{j=0}^2\|v^jF_{\hp}\|_{\mathcal{E}_{\hp}}^2.
    \end{align}
    Corollary \ref{iterated polynomial decay corollary} implies
    \begin{align}\label{energy decay estimate}
        \sum_{j=0}^2\|v^j\partial_v\uppsi_{\hp}\|_{L^2(\hp)}^2+ \sum_{j=0}^2\|u^j\partial_u\uppsi_{\scrip}\|_{L^2(\scrip)}^2\lesssim \sum_{j=0}^2\|v^jF_{\hp}\|_{\mathcal{E}_{\hp}}^2.
    \end{align}
    We now estimate $\psi$ by transport from $\hp$ via \eqref{hier}. Recall $\psi_{\hp}=\frac{1}{(2M)^3}(\mathcal{A}_2-3)F_{\hp}(v)$. Then we have
    \begin{align}
        r^3\Omega\psi(u,v)=(\mathcal{A}_2-3)F_{\hp}(v)-\int_{u}^{\infty}d\bar{u}\,\frac{\Omega^2}{r^2}\Psi(\bar{u},v).
    \end{align}
    On any interval $[u,\tilde{u}]$ we have
        \begin{align}
        \begin{split}
            \left(\int_{u}^{\tilde{u}}d\bar{u}\, \frac{\Omega^2}{r^2}\|\Psi\|_{L^2(S^2)}\right)^2\leq \int_{u}^{\tilde{u}}d\bar{u}\frac{\Omega^2}{r^2} \int_{u}^{\tilde{u}}d\bar{u}\frac{\Omega^2}{r^2}\|\Psi\|_{L^2(S^2)}^2.
        \end{split}
    \end{align}
    Let $\{u_n\}$ be a dyadic sequence, and divide the $u$-integral into
    \begin{align}
        \begin{split}
            \int_{u}^{\infty}d\bar{u}\, \frac{\Omega^2}{r^2}\|\Psi\|_{L^2(S^2)}=\int_{u}^{v/2}d\bar{u}\, \frac{\Omega^2}{r^2}\|\Psi\|_{L^2(S^2)}+\int_{v/2}^{\infty}d\bar{u}\, \frac{\Omega^2}{r^2}\|\Psi\|_{L^2(S^2)}.
        \end{split}
    \end{align}
    For the interval $[u_j,u_{j+1}]$, we have by energy conservation and \eqref{energy decay estimate}
    \begin{align}
        \begin{split}
            \left(\int_{u_j}^{u_{j+1}}d\bar{u}\, \frac{\Omega^2}{r^2}\|\Psi\|_{L^2(S^2)}\right)^2\lesssim 2^j v^{-2}\times 2^{-4j}{E}=v^{-2}2^{-3j}{E},
        \end{split}
    \end{align}
    for $E:=\sum_{j=0}^{2}\|v^jF_{\hp}\|_{\mathcal{E}_{\hp}}^2$. Similarly, by energy conservation and \eqref{energy decay estimate},
    \begin{align}
        \left(\int_{v/2}^{\infty}d\bar{u}\frac{\Omega^2}{r^2}\|\Psi\|_{L^2(S^2)}\right)^2\lesssim v^{-4}E\int_{v/2}^{\infty}d\bar{u}\frac{\Omega^2}{r^2}\lesssim v^{-4}E.
    \end{align}
    We have shown that
    \begin{align}
        \|r^3\Omega\psi(u,v)\|_{L^2(S^2)}\leq \|(\mathcal{A}_2-3)F_{\hp}(v)\|_{L^2(S^2)}+\sqrt{E} v^{-1}.
    \end{align}
    Note that $v^2F_{\hp}\in\mathcal{E}_{\hp}$ implies
    \begin{align}
        \|\partial_vv^2F_{\hp}\|^2_{L^2(\hp)}+\|(\mathcal{A}_2-3)^2v^2F_{\hp}\|^2_{L^2(\hp)}\lesssim \|v^2F_{\hp}\|^2_{\mathcal{E}_{\hp}}.
    \end{align}
    Let $G=v^2 F_{\hp}$. The fundamental theorem of calculus gives
    \begin{align}
        \|(\mathcal{A}_2-3)G\|_{L^2(S^2)}^2\leq 2\|(\mathcal{A}_2-3)^2G\|_{L^2(\hp)}\|\partial_v G\|_{L^2(\hp)}.
    \end{align}
    We thus derive
    \begin{align}
        \|(\mathcal{A}_2-3)F_{\hp}\|_{L^2(S^2)}\lesssim v^{-2}\sqrt{E},
    \end{align}
    and conclude
    \begin{align}\label{6.70}
        \|r^3\Omega\psi(u,v)\|_{L^2(S^2)}\lesssim \sqrt{E}v^{-1}.
    \end{align}
    We now repeat the above to gain decay estimates for $\alpha$. We have from \eqref{hier},
    \begin{align}
        \|r\Omega^2\alpha(u,v)\|_{L^2(S^2)}\leq 2M\|\upalpha_{\hp}(v)\|_{L^2(S^2)}+\int_{u}^{\infty}d\bar{u}\;\frac{\Omega^2}{r^2}r^3\Omega\|\psi(\bar{u},v)\|_{L^2(S^2)}.
    \end{align}
    We split the integral at $\bar{u}=v/2$. For the integral over $[u,v/2]$ we have derived above that
    \begin{align}
        \int_u^{v/2}d\bar{u}\,\frac{\Omega^2}{r^2}r^3\Omega\|\psi\|_{L^2(S^2)} \lesssim v^{-2}\sqrt{E}.
    \end{align}
    We also have for $\bar{u}\geq v/2$ that
    \begin{align}
        \int_{v/2}^{\infty}d\bar{u}\,\frac{\Omega^2}{r^2}r^3\Omega\|\psi\|_{L^2(S^2)} \lesssim v^{-2}\sqrt{E}\int_{v/2}^{\infty}d\bar{u}\frac{\Omega^2}{r^2}\lesssim v^{-2}\sqrt{E}.
    \end{align}
    We conclude
    \begin{align}
        \|r\Omega^2\alpha(u,v)\|_{L^2(S^2)}^2\lesssim (2M)^2\|\upalpha_{\hp}\|^2_{L^2(S^2)}+v^{-4}E.
    \end{align}
    Since $2M\upalpha_{\hp}=\partial_vF_{\hp}-\frac{1}{2M}F_{\hp}$, we can multiply the above by $v^2$ and integrate for any fixed $u$ to find 
    \begin{align}
        \int_{v}^{\infty}\int_{S^2}d\bar{v}d\mathrm{Vol}_{S^2} r^4|\alpha|^2\lesssim \int_{v}^{\infty}d\bar{v}\,\bar{v}^2\|\upalpha_{\hp}\|^2_{L^2(S^2)}+E\int_{v}^{\infty}d\bar{v}\,\bar{v}^{-2}\lesssim E.
    \end{align}
\end{proof}

\subsubsection{Construction of a solution to the full system}

\begin{proof}[Proof of Theorem \ref{linearised gravity thm}]
    For $V_1>1$, denote by $\mathcal{U}$ the following region, expressed in Kruskal coordinates:
    \begin{align}
        \mathcal{U}=\{(U,V,\theta^A)\in[-1,0]\times[1,V_1]\times S^2\}.
    \end{align}
    Starting from $\xlins_{\hp}$, we find $\alins_{\hp}$ via
    \begin{align}
        \left(\partial_v-\frac{1}{2M}\right)\xlins_{\hp}=-\alins_{\hp}.
    \end{align}
    We apply Theorem \ref{plus two thm} to find $\alin$ and $\Psilin$. Observe that $F_{\hp}=-2M\xlins_{\hp}$. Thus, by
    Proposition \ref{estimate on alin near scrip prop}, we have
    \begin{align}\label{6.77}
        \int_{\mathscr{C}_{u_0}}d\bar{v}d\mathrm{Vol}_{S^2}\;r^4|\alin|^2\lesssim \sum_{j=0}^{2}\|v^j \xlins_{\hp}\|_{\mathcal{E}_{\hp}}^2
    \end{align}
    Moreover, since $\partial_v\xlin_{\hp}\in\mathcal{E}_{\hp}$, the horizon data for $r\Omega^2\alin$ and $r^3\Omega\plin$ belong to $H^1_{{loc}}(\mathcal{U})$. Since $\Psilin\in H^1_{{loc}}(\mathcal{U})$ by Theorem \ref{RW thm}, integrating \eqref{hier} in regular coordinates gives
    \begin{align}
        \Omega^2\alin\in H^1_{{loc}}(\mathcal{U}).
    \end{align}
    Integrating the same transport equations after commuting with $\partial_v$ and angular derivatives gives that the restriction of $\alin$ to $u=0$ belongs to $H^1_{{loc}}(\mathcal{U})$.
    
    We now construct an initial data set on $u=0$, $v=0$ in the initial data gauge of \cite{DHR16}. Set $\bmlin=0$ on $u=0$, and define $\xlin$ by integrating forwards from $v=0$ with vanishing data at $v=0$,
    \begin{align}
        \frac{r^2}{\Omega}\xlin=-\int_{0}^{v}d\bar{v}\,r^2\alin,
    \end{align}
    and define $\glinh$ by integrating backwards from $\scrip$ with vanishing data at $\scrip$,
    \begin{align}
        \glinh=-2\int_{v}^{\infty}d\bar{v}\,\Omega\xlin.
    \end{align}
    At $(u,v)=(0,0)$, we have
    \begin{align}\label{corner thing}
        \glinh(0,0)=2\int_{0}^{\infty}d\bar{v}\, r\alin.
    \end{align}
    On $v=0$, we prescribe $\xblin=0$ and $\glinh$ covariantly constant. On the horizon sphere, define $\trx=\Omega^{-2}\trxbar=0$, $\elin=0$. 
    Define $C$ by solving
    \begin{align}
        (\lapo+2)C=\divo^2\glinh(0,0),
    \end{align}
    and prescribe on $v=0$ that $\tr\glin=2C$. We now take 
    \begin{align}
        \Olin|_{v=0}=\Olin|_{u=0}=-\frac{C}{4}.
    \end{align}
    We have thus prescribed a seed initial data set in the sense of Definition 8.1 of \cite{DHR16}. We now verify that this seed initial data set satisfies the gauge conditions of Definition 9.1 of \cite{DHR16}.
    
    Our prescription gives $\olin=0$ on $u=0$ and $\olinb=0$ on $v=0$. It follows from \eqref{D3TrChibar} that $\trxbar=0$ on $v=0$. The Codazzi equation \eqref{elliptic equation 1} then implies $\bblin=-r^{-1}\Omega\elin$ on $v=0$. Equation \eqref{D3eta} and the vanishing of $\elin$ on the horizon sphere imply that $\elin=0$ for $v=0$, thus $\bblin=0$ on $v=0$. Equation \eqref{Formula for K} implies $\Klin=0$ on $v=0$. Therefore, on the horizon sphere we have that $\rlin=0$. By \eqref{Bianchi-0}, we have $\rlin=0$ on $v=0$. Thus by \eqref{Gauss}, we have on $v=0$ that $\trx=-r^{-1}\Omega^2 C$. 
    Take $R=r(0,0)$. Since $\olin=0$ on $u=0$, we have by \eqref{D4TrChi} that $\trx=-\frac{R \Omega^2}{r^2}C$. Using \eqref{metric transport in 4 direction trace}, we find $\tr\glin=\frac{2R}{r}C$. By \eqref{Formula for K}, we have $r^2\Klin=-\frac{R}{2r}(\lapo+2)C+\frac{1}{2}\divo^2\glinh$. Equation \eqref{T+2} gives 
    \begin{align}
        r^2\mathcal{A}_2\alin=\nablav r^4\Omega^{-1}\plin+r^3\Omega\plin+6Mr\alin.
    \end{align}
    Integrating in $v$ and using \eqref{6.70} and \eqref{6.77}, we obtain
    \begin{align}
        \begin{split}
            \left\|\mathcal{A}_2\frac{r^2}{\Omega}\xlin\right\|_{L^2(S^2)}\lesssim \log(2+v).
        \end{split}
    \end{align}
    Consequently,
    \begin{align}
        \begin{split}
            \|\mathcal{A}_2\glinh\|_{L^2(S^2)}\lesssim \frac{\log(2+v)}{1+v}\longrightarrow0.
        \end{split}
    \end{align}
    This shows that $\slno^i\glinh\longrightarrow0$ in $L^2(S^2)$ as $v\longrightarrow\infty$ for $i=0,1,2$, thus $r^2\Klin\longrightarrow0$ as $v\longrightarrow\infty$.
    
    We have thus constructed a seed initial data set satisfying the initial-data normalisation conditions of Definition 9.1 of \cite{DHR16}. The construction in the proof of Theorem 8.1 of \cite{DHR16} carries over directly to the present setting, the same successive integrations being justified at the regularity of our data by the estimates below, giving a solution $\mathscr{S}$ to the linearised Einstein equations in the region $\{u\geq0, v\geq0\}$ arising from these data.

    We verify that the initial data set we construct for the full system gives the same data for $\alin$ as the data induced by Theorem \ref{plus two thm}, then the uniqueness clause of the characteristic value problem for \eqref{T+2} guarantees that the two are identical. Clearly, we must show that $\alin$ arising from our construction here vanishes on $v=0$. Since we have that $\elin=0$, $\xblin=0$ on $v=0$, equation \eqref{D3Chihat} implies that $\xlin=0$ on $v=0$, as we have $\xlin(0,0)=0$ by construction. Next, since $\eblin=-\frac{1}{2}\sln C$, $\trx=-\frac{\Omega^2}{r}C$, we find from \eqref{elliptic equation 2} that $\blin=0$ on $v=0$. Equation \eqref{Bianchi+2} then implies that $\alin=0$ on $v=0$.

    Restricting the transport equation for the linearised outgoing shear to \(\mathscr H^+\) and appealing to uniqueness for ordinary differential equations, we conclude that \(\mathscr S\) attains the prescribed radiation field on $\hp\cap\{v\geq0\}$.

    To show that $\ablin$ extends to $\mathscr{M}$ via Theorem \ref{minus two thm} such that \eqref{eq:227}, \eqref{eq:228} are satisfied, we simply extend $\ablins_{\hp}$ to have value $0$ on $v\leq0$. Thus $\Psilinb$ also extends to $0$ on $v\leq0$. We note that $\Psilinb$ satisfies (see (4.11) of \cite{M2050})
    \begin{align}
        \Psilinb|_{\hp}=2\fancydstarring_2\fancydstarring_1(r^3\rlin,r^3\slin)+12M^2\xlins_{\hp}.
    \end{align}
    Note that the vanishing of $\xblin$, $\bblin$, $\rlin$, $\slin$ and $\xlin$ on $v=0$, together with \eqref{D3Chihatbar}, \eqref{Bianchi-2}, and the above identity, implies that
    \begin{align}
        \underline{\alpha}_{\mathscr H^+}(0)
        =\partial_v\underline{\alpha}_{\mathscr H^+}(0)
        =\underline{\Psi}_{\mathscr H^+}(0)=0.
    \end{align}
    Since $\trx|_{\hp}=0$, equations \eqref{Bianchi+0}, \eqref{Bianchi+0*} and \eqref{elliptic equation 2} imply
    \begin{align}
        \partial_v\Psilinb|_{\hp}=-2M\left[2\fourthorder-6M\partial_v\right]\xlins_{\hp}.
    \end{align}
    Arguing exactly as in the proof of Theorem \ref{plus two thm}, we have
    \begin{align}
        \|\Psilinb|_{\hp}\|_{\RWspace}=\|\xlins_{\hp}\|_{\mathcal{E}_{\hp}}.
    \end{align}
    At the same time, restricting \eqref{hier'} to $\hp$ gives
    \begin{align}
        \Psilinb|_{\hp}=(2M)^3(2M\partial_v+1)(2M\partial_v+2)\ablins_{\hp}.
    \end{align}
    Since $\underline{\Psi}_{\hp}\in L^2(\hp)$, integrating the above equation twice from vanishing initial data and applying Young’s convolution inequality gives $\ablin_{\hp}\in L^2(\hp)$.
    Thus we have by the definition of the norm of $\minustwospace$ that
    \begin{align}
        \|\ablins_{\hp}\|_{\minustwospace}=\|\Psilinb|_{\hp}\|_{\RWspace}.
    \end{align}
    We may thus apply Theorem \ref{minus two thm} to obtain a solution $\underline{\alpha}$ to \eqref{T-2} on $\mathscr{M}$. Since this solution agrees with $\ablin$ on $\hp\cap\{v\geq0\}$ and $\{v=0\}$, uniqueness for the sideways characteristic value problem implies that $\underline{\alpha}$ and $\ablin$ are identical. 
    It remains to establish \eqref{eq:227} and \eqref{eq:228} throughout $\mathscr{M}$. It is evident by our construction that 
    \begin{align}
        \TSp[\alpha,\underline\alpha]:=\frac{1}{r^3}\nablav \frac{r^2}{\Omega^2}\nablav\underline\Psi-2r^4\slashed{\mathcal{D}}^*_2\slashed{\mathcal{D}}^*_1\overline{\slashed{\mathcal{D}}}_1\slashed{\mathcal{D}}_2 {\alpha}+6M\left[\Omega\slashed{\nabla}_4+\Omega\slashed{\nabla}_3\right]{\alpha}
    \end{align}
    is such that $\Omega^2\TSp|_{\hp}=0$. Since both $\ablin$ and $\alin$ vanish for $v\leq0$, we conclude that $\TSp=0$ on $\mathscr{M}$, since $\TSp$ satisfies \eqref{T+2} (see Lemma 9.1 of \cite{Mas20}). By Lemma 9.2 of \cite{Mas20}, and the fact that $\alin$, $\ablin$ vanish on $v\leq0$, we also have that \eqref{eq:227} holds on $\mathscr{M}$.  
    
    To prove the uniqueness clause, note that the vanishing of $\xlins_{\hp}$ implies $\alins_{\hp}=0$, leading to $\partial_V^4(V^2\ablins_{\hp})=0$ by the Teukolsky--Starobinsky identity \eqref{TS on hp}. Then $\ablins_{\hp}$ has the form
    \begin{align}
        \ablins_{\hp}=Ae^{\frac{v}{2M}}+B+Ce^{-\frac{v}{2M}}+De^{-\frac{v}{M}}.
    \end{align}
    In order for $\ablins_{\hp}$ to belong in $\minustwospace$, we must have $A=B=C=D=0$. Thus $\ablin$ has a vanishing trace on both $\hp$ and $\hm$, and consequently $\ablin=0$ everywhere. We now apply \eqref{eq:228} with $\Psilinb=0$ to get
    \begin{align}\label{11}
        \left[-2\fourthorder+6M\partial_u\right]\alins_{\hm}=0,
    \end{align}
    while \eqref{TS on hm} implies
    \begin{align}\label{22}
        (2M\partial_u-1)2M\partial_u (2M\partial_u+1) (2M\partial_u-2)\alins_{\hm}=0.
    \end{align}
    Each of the two equations above can be solved for each spherical harmonic mode of $\alins_{\hm}$. Since $\ell\geq2$, the only common solution to \eqref{11} and \eqref{22} is $\alins_{\hm}=0$. Thus $\alin=0$ everywhere.
    We now claim that the solution $\mathscr{S}$ is asymptotically flat in the sense of Definition 8.2 of \cite{DHR16}. Indeed, the initial data normalisation requires $\olin=0$, $\bmlin=0$ along $u=0$. The vanishing of $\alin$ implies by \eqref{D4Chihat} that $r^2\xlin$ and $\glinh$ are bounded along $u=0$. The remaining estimates in Definition 8.2 of \cite{DHR16} immediately apply to all orders. By Theorem B.1 of \cite{DHR16}, $\mathscr{S}$ is the sum of a linearised Kerr solution and a pure gauge solution. Restricting attention to the $\ell\geq2$ components, the uniqueness of the initial data normalisation in Theorem 9.1 of \cite{DHR16} implies $\mathscr{S}_{\ell\geq2}=0$.

    Finally, we prove the $H^1_{loc}$ extendibility of the components of $\mathscr{S}$. This step essentially relies on the fact that we have already shown in Theorems \ref{RW thm}, \ref{plus two thm}, \ref{minus two thm} that the gauge invariant components of $\mathscr{S}$ are all extendible across $\hp$. The extendibility of the remaining components is simply a consequence of the regularity of the gauge-invariant quantities and the initial data gauge, as we now show below.
    
    Let us first assume that the gauge invariant components satisfy
    \begin{align}\label{regularity assumption 1}
        \Omega^2\alin, \Omega^{-2}\ablin, \Omega\plin, \Omega^{-1}\pblin, \Psilin, \Psilinb \in H^1(\mathcal{U}).
    \end{align}
    Assume moreover that 
    \begin{align}\label{regularity assumption 2}
        r^2\alin, r^3\Omega\plin, \slno r^3\Omega\plin \in L^2({\mathscr{C}}_{0}\cap\{v\geq0\}).
    \end{align}
    We show under these assumptions that the components of the system, expressed in the horizon regular frame $(\Omega^{-2}\partial_u,\partial_v, \partial_A)$, are all in $H^1(\mathcal{U})$.
    
    Integrating \eqref{D4Chihat},
    \begin{align}
        \nablav r^2\Omega\xlin-\frac{2M}{r^2}r^2\Omega\xlin=-r^2\Omega^2\alin,
    \end{align}
    and applying Gr\"onwall's inequality gives $\Omega\xlin\in H^1(\mathcal{U})$. Using that
    \begin{align}
        r^3\Omega\plin=-2r^2\fancydstarring_2\Omega\blin+6M\Omega\xlin,
    \end{align}
    we immediately conclude that $\sln\Omega\blin\in H^1(\mathcal{U})$. We write \eqref{T+2} as
    \begin{align}\label{weird thing}
        r\mathcal{A}_2\alin=\nablav (r^3\Omega^{-1}\plin)+2r^2\Omega\plin+6M\alin.
    \end{align}
    We integrate the above and use \eqref{corner thing} to get
    \begin{align}
        \mathcal{A}_2\glinh|_{(u,v)=(0,0)}=2\int_{0}^{\infty}d\bar{v}\,\left(2r^2\Omega\plin+6M\alin\right).
    \end{align}
    We immediately have $\glinh|_{(u,v)=(0,0)}\in H^2(S^2)$. We can gain 2 more angular derivatives by noting that \eqref{T+2} implies
    \begin{align}
        \left(\mathcal{A}_2-2+\frac{6M}{r}\right)r^3\Omega\plin=\nablav\Psilin+6Mr\Omega^2\alin,
    \end{align}
    which implies that $\slno^2 r^3\plin(u,v)|_{u=0} \in L^2({\mathscr{C}}_0\cap\{v\geq 0\})$. Similarly, integrating \eqref{weird thing} in $v$ implies that $\int_{v}^{\infty}d\bar{v}\, r\mathcal{A}_2\alin\in L^2(S^2)$. Therefore, $\Olin|_{(u,v)=(0,0)}\in H^4(S^2)$, thus $\eblin|_{(u,v)=(0,0)}\in H^3(S^2)$. We may then integrate \eqref{D4etabar} noting that $\olin|_{u=0}=0$, and we get $\slno^{i}\eblin\in L^2({\mathscr C}_0\cap\mathcal U)$, for $i=0,1,2$. We now integrate \eqref{D4Chihatbar} to find $\xblin\in H^1(\mathscr{C}_0\cap\mathcal{U})$, thus we can integrate \eqref{D3Chihatbar} to find that $\Omega^{-1}\xblin\in H^1(\mathcal{U})$. Using \eqref{Bianchi-2} and \eqref{hier'}, we immediately conclude that $\slno\Omega^{-1}\bblin\in H^1(\mathcal{U})$. It is now immediate by \eqref{D3etabar} and \eqref{D4eta} that $\elin, \eblin\in H^1(\mathcal{U})$, thus we also have that $\Olin\in H^1(\mathcal{U})$. Recalling that
    \begin{align}
        \Psilin=2\fancydstarring_2\fancydstarring_1(r^3\rlin,-r^3\slin)+6M(r\Omega\xlin-r\Omega\xblin),
    \end{align}
    we immediately have that $\slno^i\rlin,\slno^i\slin \in H^1(\mathcal{U})$ for $i=0,1,2$. We integrate \eqref{transport equation of little omega} (and its commuted versions) to find $\olin,\Omega^{-2}\olinb\in H^1(\mathcal{U})$. Similarly, we use \eqref{D4TrChi} and \eqref{D4TrChiBar} to find $\trx,\Omega^{-2}\trxbar\in H^1(\mathcal{U})$. The metric components are easily seen to be in $H^1(\mathcal{U})$ by integrating \eqref{metric transport in 4 direction trace}, \eqref{metric transport in 4 direction traceless}, and \eqref{partial_u b}, noting that $\glinh$ is covariantly constant along $\{v=0\}$ and we have that $\glinh|_{(u,v)=(0,0)}\in H^4(S^2)$.

    It remains to justify \eqref{regularity assumption 1} and \eqref{regularity assumption 2}. Since $\alin$ and $\Psilin$  were found via Theorem \ref{plus two thm} and $\ablin$, $\Psilinb$ were found via Theorem \ref{minus two thm}, we have that $\Psilin, \Psilinb\in H^1(\mathcal{U})$. We also recall that the assumption that $\partial_v\xlins_{\hp}\in\mathcal E_{\hp}$ ensures that the horizon data for $r\Omega^2\alin$ and $r^3\Omega\plin$ belong to $H^1_{{loc}}$. Integrating \eqref{hier} gives $\Omega^2\alin, \Omega\plin\in H^1(\mathcal{U})$. Integrating \eqref{hier'} from vanishing data on $v=0$ gives  $\Omega^{-2}\ablin, \Omega^{-1}\pblin\in H^1(\mathcal{U})$. Proposition \ref{estimate on alin near scrip prop} gives us that $r^2\alin\in L^2(\mathscr{C}_0\cap\{v\geq0\})$. 
\end{proof}

\printbibliography

\end{document}